\documentclass[journal]{IEEEtran}
\ifCLASSINFOpdf
\else
   \usepackage{graphicx}
   \graphicspath{{../eps/}}
   \DeclareGraphicsExtensions{.eps}
\fi

\usepackage{amsmath}
\usepackage{amsfonts,amssymb}
\usepackage{amssymb}
\usepackage{wrapfig}
\usepackage{psfrag}
\usepackage{epstopdf}
\usepackage{cite}
\usepackage{graphicx}
\usepackage{subfigure}
\usepackage{threeparttable}
\usepackage{cases}
\usepackage{subeqnarray}
\usepackage{color}
\usepackage{underscore}
\usepackage{verbatim}
\usepackage{bm}
\usepackage{stfloats}
\usepackage{xpatch}
\usepackage{makecell}
\newtheorem{theorem}{Theorem}
\newtheorem{lemma}{Lemma}

\newtheorem{algorithm}{Algorithm}

\usepackage{algorithm}
\usepackage{algorithmic}
\usepackage[table]{xcolor}
\makeatletter
\def\fs@tightalgo{%
    \fs@ruled
    \def\@fs@post{\kern2pt\hrule\kern-10pt}%
}
\makeatother

\makeatletter
\g@addto@macro\normalsize{%
  \setlength{\abovedisplayskip}{2.5pt}
  \setlength{\belowdisplayskip}{2.5pt}
  \setlength{\abovedisplayshortskip}{0pt}
  \setlength{\belowdisplayshortskip}{2.5pt}
}
\makeatother

\AtBeginDocument{\normalsize}
\begin{document}
\title{Formation Optimization for MIMO UAV Swarm Communications with Coordinated User Mobility}
%
%
\author{Haiquan~Lu,~\IEEEmembership{Member,~IEEE,}
        Yong~Zeng,~\IEEEmembership{Fellow,~IEEE,}
        Long~Shi,~\IEEEmembership{Senior Member,~IEEE,}\\
        Shaodan~Ma,~\IEEEmembership{Senior Member,~IEEE,}
        and
        Rui~Zhang,~\IEEEmembership{Fellow,~IEEE}
\thanks{Haiquan Lu and Long Shi are with the School of Electronic and Optical Engineering, Nanjing University of Science and Technology, Nanjing 210094, China (e-mail: \{haiquanlu, longshi\}@njust.edu.cn).}
\thanks{Yong Zeng is with the National Mobile Communications Research Laboratory, Southeast University, Nanjing 210096, China, and is also with the Purple Mountain Laboratories, Nanjing 211111, China (e-mail: \mbox{yong_zeng@seu.edu.cn}). }
\thanks{Shaodan Ma is with the State Key Laboratory of Internet of Things for Smart City and the Department of Electrical and Computer Engineering, University of Macau, Macao SAR, China (e-mail: shaodanma@um.edu.mo).}
\thanks{Rui Zhang is with the Department of Electrical and Computer Engineering, National University of Singapore, Singapore 117583 (e-mail: elezhang@nus.edu.sg).}
\vspace{-0.9cm}
}

\maketitle

 \begin{abstract}
 The integration of communication, sensing, and control capabilities enables future wireless networks to coordinate the mobility of autonomous devices such as unmanned aerial vehicles (UAVs), thus providing new degrees of freedom (DoFs) for multi-user multiple-input multiple-output (MU-MIMO) communications. This paper investigates the uplink MU-MIMO average achievable sum-capacity maximization problem by jointly optimizing the transmit covariance matrices and formation of UAV users, including their three-dimensional (3D) locations and orientations. To gain useful insights, we first study a relaxed static UAV swarm formation optimization problem and characterize the maximum sum-capacity. It is shown that by properly placing the UAV users at locations with mutually orthogonal channels, each user can achieve the full beamforming gain, and the system simultaneously achieves the full multi-user spatial multiplexing gain. Then, the UAV swarm formation is optimized under practical constraints for the general case without imposing the constraints of channel orthogonality. Next, we minimize the transition time for UAV users to move from their initial locations to final locations via this formation, thus increasing the time available for communication at the optimized formation. To tackle this problem, a two-stage algorithm based on bipartite matching and successive convex approximation (SCA) technique is proposed. Last, for the general average achievable sum-capacity maximization problem, we propose an alternating optimization algorithm to optimize the range and direction components of UAV swarm trajectories via the SCA and codebook-based dynamic programming (DP) algorithm, respectively. Numerical results demonstrate that the proposed schemes achieve significant performance gains over benchmark schemes by exploiting the design DoFs brought by UAV swarm formation optimization.
 \end{abstract}


\IEEEpeerreviewmaketitle
 \vspace{-0.5cm}
\section{Introduction}
 The rapid development of the low-altitude economy has spurred growing demand for unmanned aerial vehicles (UAVs) and electric vertical take-off and landing (eVTOL) aircraft, so as to support the diverse applications, such as logistics and delivery, infrastructure inspection, emergency response and rescue, and environmental monitoring \cite{jiang2025integrated,lu2026wireless,song2025overview}. As the scale and complexity of these applications continue to expand, a single UAV is in general insufficient to accomplish the required tasks due to its limited onboard energy and operational range, thus motivating the deployment of UAV swarms to perform large-scale and complex tasks. In particular, UAV swarm-enabled applications usually involve multiple UAVs simultaneously collecting and transmitting large amount of data, which impose the stringent requirements on the communication capacity and latency of air-to-ground links \cite{zeng2019cellular}. To meet these requirements, integrating UAVs into terrestrial cellular networks as aerial users emerges as a promising approach to provide high-capacity and low-latency connectivity for UAV swarm operations, giving rise to the paradigm of cellular-connected UAV \cite{zeng2019cellular,gao2021cellular,challita2019machine,ren2026movable}. 
 
 Extensive research efforts have been devoted to the paradigm of cellular-connected UAV communications from various aspects, including channel modeling, performance analysis, and optimization design. Specifically, due to the elevated altitude, cellular-connected UAVs are more likely to establish the line-of-sight (LoS) link with cellular base stations (BSs) compared to terrestrial users \cite{zeng2019accessing,mozaffari2019tutorial,wang2025coverage}. To characterize such channel characteristics of cellular-connected UAVs, the work in \cite{al2018modeling} proposed a statistical path loss model based on the experimental data measurements. In \cite{saboor2026trajectory}, field measurements were performed for low-altitude UAVs, which revealed the impact of UAV trajectories on channel characteristics, such as power variation and non-stationarity. Besides channel modeling, the performance analysis of cellular-connected UAVs has attracted considerable research interest \cite{lyu2019network,azari2019cellular,sun2024comp}. For example, the work in \cite{lyu2019network} analyzed the uplink and downlink three-dimensional (3D) coverage performance of cellular-connected UAVs, by taking into account the probabilistic LoS propagation, and the UAV-BS association and coupled interference. By integrating the coordinated multipoint (CoMP) transmission and non-orthogonal multiple access (NOMA), a stochastic geometry-based analytical framework was proposed in \cite{sun2024comp} to analyze the coverage probability and average ergodic rate of cellular-connected UAV networks. 
 
 Furthermore, the LoS-dominating air-to-ground channels may exacerbate the co-channel interference in cellular-connected UAV networks, which motivates the resource allocation and UAV trajectory optimization \cite{zeng2021simultaneous,zhan2024interference,yin2026pursuit}. For instance, the work in \cite{zeng2021simultaneous} investigated the UAV trajectory optimization to minimize the weighted sum of the mission completion time and expected communication outage duration, and proposed a framework of simultaneous navigation and radio mapping (SNARM) to improve the learning efficiency. In \cite{zhan2024interference}, the UAV trajectories, transmission scheduling, and power allocation were jointly optimized to improve the uplink throughput under the energy constraints. To characterize the environment-specific features, the work in \cite{li2025joint} constructed the channel knowledge map (CKM) \cite{zeng2021toward,wu2026you}, and leveraged it to maximize the minimum average rate of UAVs by jointly optimizing the trajectories and transmission power.
 
 \begin{figure}
 \setlength{\abovecaptionskip}{-0.05cm}
 \setlength{\belowcaptionskip}{-0.1cm}
 \centering
 \subfigure[The conventional human-centric users with uncontrollable mobility]{
 \begin{minipage}[t]{0.5\textwidth}
 \centering
 \centerline{\includegraphics[width=1.41in,height=0.6in]{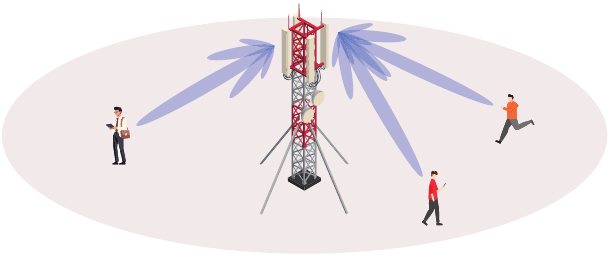}}
 \end{minipage}
 }
 \subfigure[The future UAV swarm users with coordinated user mobility]{
 \begin{minipage}[t]{0.5\textwidth}
 \centering
 \centerline{\includegraphics[width=2.4in,height=1.5in]{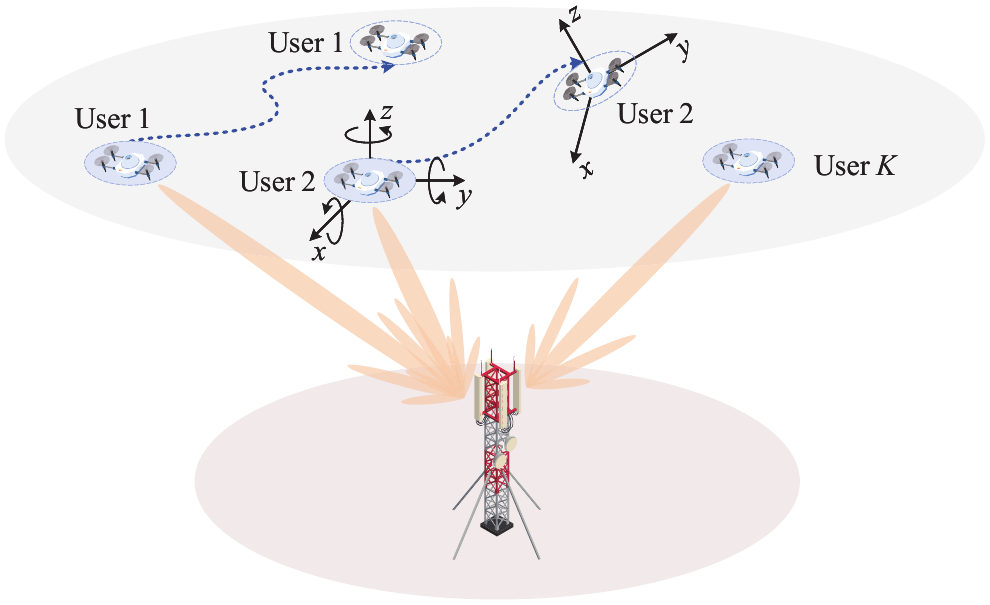}}
 \end{minipage}
 }
 \caption{An illustration of human-centric users versus UAV swarm aerial users.}
 \label{fig:illustrationofUsers}
 \vspace{-0.7cm}
 \end{figure}
 
 It is worth noting that conventional wireless networks primarily serve human-centric terrestrial users, whose mobility is usually modeled as stochastic and beyond the control of wireless networks \cite{wang2026sparse}, as illustrated in Fig.~\ref{fig:illustrationofUsers}(a). Accordingly, user locations are in general regarded as exogenous parameters in communication system optimization, rather than controllable design variables. However, with the advances in network intelligence as well as the integration of communication, sensing, and control, the sixth-generation (6G) wireless networks are envisioned to evolve from passively adapting to user mobility toward coordinating and controlling the locations of connected autonomous devices, such as UAVs, robots, and vehicles \cite{wei2026integrated,jin2025co,fang20266g}. In particular, such network-enabled coordinated user mobility facilitates the flexible adjustment of swarm formation, including locations and orientations of individual UAV users, for performance enhancement, as illustrated in Fig.~\ref{fig:illustrationofUsers}(b). 
 This capability is particularly appealing for multi-user multiple-input multiple-output (MU-MIMO) communications, since the formation of UAV users impacts both individual channel gains and inter-user interference (IUI). For example, the work in \cite{zeng2026capacity} characterized the sum-capacity of an MU-MIMO communication system with a BS and a swarm of single-antenna UAV users. The results showed that when the BS is equipped with an $M$-element uniform linear array (ULA), a judicious UAV swarm formation design enabled the simultaneous achievement of a full beamforming gain and spatial multiplexing gain, both equal to $M$. By contrast, conventional MU-MIMO systems with uncontrollable user locations generally rely on large antenna arrays with $M \gg K$, to approach the full beamforming gain \cite{ngo2013energy,marzetta2016fundamentals}, whereas the multiplexing gain is limited to $K$, where $K$ denotes the number of users. From a complementary perspective, the work in  \cite{liu2019comp} proposed a UAV-enabled CoMP architecture for uplink multi-user communications, where the UAV placement and movement were optimized to maximize the minimum average achievable rate of ground users.
 
 Nonetheless, existing studies on UAV swarm MU-MIMO communications mainly focus on 3D static formation or deployment optimization. Besides the locations, the orientations of UAV users can also be adjusted \cite{zeng2019accessing,zhou2025position}, which alters the angles of departure/arrival (AoDs/AoAs) observed in the local coordinate systems and the resulting user channels. Moreover, UAV swarm users usually need to travel from the prescribed initial to final locations, rendering the optimization of swarm locations and orientations during the operation duration important, instead of only the static formation. 
 Note that although the formation optimization of UAV swarm aerial users shares the similar idea of exploiting antenna reconfigurability for performance enhancement as movable antenna (MA)/six-dimensional movable antenna (6DMA) \cite{zhu2024movable,shao20256dModeling}, fluid antenna system (FAS) \cite{wong2021fluid}, and rotatable antenna (RA) \cite{zheng2026rotatable,chen2026rotatable}, while the main difference lies in that the former exploits the coordinated mobility of UAV users themselves, and thus their antenna locations can be adjusted over larger spatial scales. Moreover, different from \cite{zeng2026capacity} that only considers the static formation optimization for single-antenna UAV users without accounting for their orientations, in this paper, we consider an uplink MU-MIMO communication system with multi-antenna UAV swarm users, whose locations and orientations can be flexibly controlled for capacity enhancement. The main contributions of this paper are summarized as follows. 

 First, we present an MU-MIMO channel model considering the formation of UAV swarm users, and formulate an average achievable sum-capacity maximization problem by jointly optimizing the transmit covariance matrix, the location and orientation matrices. To draw useful insights, we first study a relaxed static formation optimization problem. It is shown that the simple maximal-ratio transmission (MRT) beamforming is optimal under the LoS-dominated propagation, and thus the resulting sum-capacity is independent of UAV orientations. Moreover, we derive the maximum sum-capacity in closed-form, and each user can achieve the full beamforming gain ${M_r}{M_t}$ when mutually orthogonal channels are available, where $M_r$ and $M_t$ denote the numbers of antennas at the BS and each user, respectively. For the general case with non-orthogonal user channels, an optimized UAV swarm formation is obtained. 
 
 Second, with the above optimized formation as the desired formation locations, we study the transition time minimization problem for UAV users to move from their initial locations to final locations via this formation, thus increasing the time available for communication at the optimized formation. To tackle the non-convex optimization problem, we propose a two-stage algorithm. Specifically, in stage 1, it is shown that the desired formation location assignment problem reduces to minimizing the sum of two bottleneck terms by relaxing intermediate trajectory constraints, which can be solved via bipartite matching-based algorithm. In stage 2, with the obtained assignment scheme, the UAV swarm trajectory is optimized with the successive convex approximation (SCA) technique.

 Last, for the general sum-capacity maximization problem, an alternating optimization algorithm is proposed by decomposing the UAV swarm trajectory into range and direction components. Specifically, the sub-problem of UAV swarm range component optimization is solved via the SCA technique, and the sub-problem of direction component optimization is tackled via a codebook-based dynamic programming (DP) algorithm with sequential updating across UAV users. Numerical results are provided to demonstrate the benefits of UAV swarm formation optimization for MU-MIMO communications with coordinated UAV mobility, and its significant performance gains over various benchmark schemes.  

 The rest of this paper is organized as follows. Section~\ref{sectionSystemModel} presents the system model of the MU-MIMO communication with UAV swarm users and the problem formulation. Section~\ref{sectionCapacityFormation} characterizes the maximum sum-capacity and investigates the static UAV swarm formation optimization. Section~\ref{sectionTimeTrajectory} studies the UAV swarm trajectory optimization to minimize the transition time. Section~\ref{sectionCapacityTrajectory} studies the general sum-capacity maximization problem. Numerical results are presented in Section~\ref{sectionNumericalResult}. Finally, Section~\ref{sectionConclusion} concludes this paper. 

 \vspace{-0.3cm}
\section{System Model And Problem Formulation}\label{sectionSystemModel}
 \begin{figure}[!t]
 \setlength{\abovecaptionskip}{-0.05cm}
 \setlength{\belowcaptionskip}{-0.1cm}
 \centering
 \centerline{\includegraphics[width=2.7in,height=2.0in]{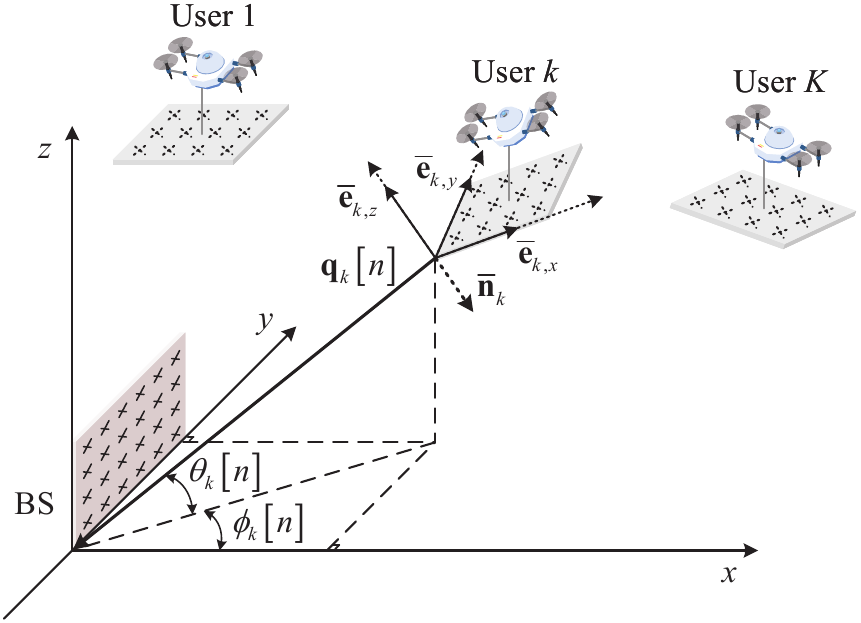}}
 \caption{MU-MIMO communication with swarm aerial users, which can flexibly adjust their locations and orientations.}
 \label{fig:systemModel}
 \vspace{-0.6cm}
 \end{figure}

 As shown in Fig.~\ref{fig:systemModel}, we consider an uplink MU-MIMO communication system, where a swarm of $K$ UAV users communicates with the ground BS. The BS and each UAV are equipped with ${M_r}$ and ${M_t}$ isotropic antennas, respectively. Let ${{\bf{x}}_k} \in {\mathbb C}^{{M_t} \times 1}$ represent the transmit signal vector of user $k$, with ${{\bf{X}}_k} \triangleq {\mathbb E}\left[ {{{\bf{x}}_k}{\bf{x}}_k^H} \right]$ being the corresponding covariance matrix, and ${{\bf{\tilde H}}_k} \in {{\mathbb C}^{{M_r} \times {M_t}}}$ represent the channel from user $k$ to the BS. The received signal at the BS is 
 \begin{equation}\label{receivedSignal}
 {\bf{y}} = \sum\limits_{k = 1}^K {{{\bf{\tilde H}}_k}{{\bf{x}}_k}}  + {\bf{z}},
 \end{equation}
 where ${\bf{z}} \sim {\cal CN}\left( {{\bf{0}},{\sigma ^2}{\bf{I}}} \right)$ represents the additive white Gaussian noise (AWGN) with zero mean and covariance matrix ${{\sigma ^2}{\bf{I}}}$. With successive interference cancellation (SIC), the sum-capacity can be obtained, given by \cite{goldsmith2003capacity,heath2018foundations}
 \begin{equation}\label{sumCapacityUncontrol}
 C = {\log _2}\left| {{\bf{I}} + \frac{1}{{{\sigma ^2}}}\sum\limits_{k = 1}^K {{{{\bf{\tilde H}}}_k}{{\bf{X}}_k}{\bf{\tilde H}}_k^H} } \right|.
 \end{equation}
 
 Note that in contrast to conventional MU-MIMO communications with human-centric users, the locations and orientations of UAV swarm users can be proactively adjusted by exploiting their inherent maneuverability. Such a coordinated mobility enables swarm formation optimization for MU-MIMO communications with UAV users. Thus, the channel of user $k$ at time instant $t$ becomes a function of its location ${{\bf{q}}_k}\left( t \right)$ and orientation ${{\bf{u}}_k}\left( t \right)$, which is denoted as ${{{\bf{\tilde H}}}_k}\left( {{{\bf{q}}_k}\left( t \right),{{\bf{u}}_k}\left( t \right)} \right)$, where $0 \le t \le T$, with $T$ being the total operation duration. 
 
 To characterize the benefits brought by the coordinated user mobility, we consider a 3D Cartesian coordinate system (CCS), as illustrated in Fig.~\ref{fig:systemModel}. The BS and each UAV are equipped with a uniform planar array (UPA), and the adjacent antennas are separated by $d = \lambda/2$, where $\lambda$ is the signal wavelength. Without loss of generality, the BS antenna array is deployed on the $y$-$z$ plane of the global CCS, whose unit vectors along the $x$-, $y$-, and $z$-axes are denoted by ${\bf{e}}_x$, ${\bf{e}}_y$, and ${\bf{e}}_z$, respectively. Let the bottom-left antenna of the BS be the reference point, with its position at the origin. Thus, the position of the $\left( {{m_{r,y}},{m_{r,z}}} \right)$-th antenna of the BS is ${{\bf{b}}_{{m_{r,y}},{m_{r,z}}}} = {\left[ {0,\left( {{m_{r,y}} - 1} \right)d,\left( {{m_{r,z}} - 1} \right)d} \right]^T}$,  $1 \le {m_{r,y}} \le {M_{r,y}}$, $1 \le {m_{r,z}} \le {M_{r,z}}$, where ${M_{r,y}}$ and ${M_{r,z}}$ represent the number of antennas along the $y$- and $z$-axes, respectively, with $M_r = {M_{r,y}}{M_{r,z}}$. Moreover, the operation time $T$ is discretized into $N$ time slots with a sufficiently small interval ${\delta _t}$, such that $T = N{\delta _t}$.
 
 Similarly, let the bottom-left antenna be the reference point for UAV user $k$, $k \in {\cal K} \triangleq \left\{ {1,2, \cdots ,K} \right\}$, whose location at slot $n$ is denoted as ${{\bf{q}}_k}\left[ n \right] = {r_k}\left[ n \right]{{\bf{d}}_k}\left[ n \right]$, $n = 0, \cdots, N$, where ${r_k}\left[ n \right]$ is the distance from the origin, and ${{\bf{d}}_k}\left[ n \right] = {\left[ {\cos {\theta _k}\left[ n \right]\cos {\phi _k}\left[ n \right],\cos {\theta _k}\left[ n \right]\sin {\phi _k}\left[ n \right],\sin {\theta _k}\left[ n \right]} \right]^T}$ denotes the direction vector, with ${{\theta _k}\left[ n \right]}$ and ${{\phi _k}\left[ n \right]}$ being the elevation and azimuth AoAs, respectively. Denote by ${{\bf{u}}_k}\left[ n \right] = {\left[ {{u_{k,x}}\left[ n \right],{u_{k,y}}\left[ n \right],{u_{k,z}}\left[ n \right]} \right]^T}$ the orientation vector for user $k$ at slot $n$, where ${{u_{k,x}}\left[ n \right]}$, ${{u_{k,y}}\left[ n \right]}$, and ${{u_{k,z}}\left[ n \right]}$ denote the orientation angles about $x$-, $y$-, and $z$-axes, respectively. Then, the rotation matrix of user $k$ at slot $n$ can be expressed as \cite{lynch2017modern}
 \begin{equation}\label{rotationMatrix}
 {\bf{R}}\left( {{{\bf{u}}_k}\left[ n \right]} \right) = {{\bf{R}}_z}\left( {{u_{k,z}}\left[ n \right]} \right){{\bf{R}}_y}\left( {{u_{k,y}}\left[ n \right]} \right){{\bf{R}}_x}\left( {{u_{k,x}}\left[ n \right]} \right),
 \end{equation}
 where 
 \begin{equation}
 {\small
 {{\bf{R}}_x}\left( {{u_{k,x}}\left[ n \right]} \right) = \left[ {\begin{array}{*{20}{c}}
 1&0&0\\
 0&{\cos \left( {{u_{k,x}}\left[ n \right]} \right)}&{ - \sin \left( {{u_{k,x}}\left[ n \right]} \right)}\\
 0&{\sin \left( {{u_{k,x}}\left[ n \right]} \right)}&{\cos \left( {{u_{k,x}}\left[ n \right]} \right)}
 \end{array}} \right],}
 \end{equation}
 \begin{equation}
 {\small
 {{\bf{R}}_y}\left( {{u_{k,y}}\left[ n \right]} \right) = \left[ {\begin{array}{*{20}{c}}
 {\cos \left( {{u_{k,y}}\left[ n \right]} \right)}&0&{\sin \left( {{u_{k,y}}\left[ n \right]} \right)}\\
 0&1&0\\
 { - \sin \left( {{u_{k,y}}\left[ n \right]} \right)}&0&{\cos \left( {{u_{k,y}}\left[ n \right]} \right)}
 \end{array}} \right],}
 \end{equation}
 and
 \begin{equation} 
 {\small
 {{\bf{R}}_z}\left( {{u_{k,z}}\left[ n \right]} \right) = \left[ {\begin{array}{*{20}{c}}
 {\cos \left( {{u_{k,z}}\left[ n \right]} \right)}&{ - \sin \left( {{u_{k,z}}\left[ n \right]} \right)}&0\\
 {\sin \left( {{u_{k,z}}\left[ n \right]} \right)}&{\cos \left( {{u_{k,z}}\left[ n \right]} \right)}&0\\
 0&0&1
 \end{array}} \right].}
 \end{equation}
 
 Let ${{\bf{\bar c}}_{{m_{t,x}},{m_{t,y}}}} = {\left[ {\left( {{m_{t,x}} - 1} \right)d,\left( {{m_{t,y}} - 1} \right)d,0} \right]^T}$ represent the position of the $\left( {{m_{t,x}},{m_{t,y}}} \right)$-th antenna for each UAV in the local CCS, $1 \le {m_{t,x}} \le {M_{t,x}}$, $1 \le {m_{t,y}} \le {M_{t,y}}$, where ${M_{t,x}}$ and ${M_{t,y}}$ represent the number of antennas along the $x$- and $y$-axes for each UAV, respectively, with $M_t = {M_{t,x}}{M_{t,y}}$. Then, the position of the $\left( {{m_{t,x}},{m_{t,y}}} \right)$-th antenna of user $k$ at slot $n$ in the global CCS is ${{\bf{c}}_{k,{m_{t,x}},{m_{t,y}}}}\left[ n \right] = {{\bf{q}}_k}\left[ n \right] + {\bf{R}}\left( {{{\bf{u}}_k}\left[ n \right]} \right){{{\bf{\bar c}}}_{{m_{t,x}},{m_{t,y}}}}$. 
 
 Let ${\bf{Q}} \triangleq \left\{ {{{\bf{q}}_k}\left[ n \right],\forall k,n} \right\}$ and ${\bf{U}} \triangleq \left\{ {{{\bf{u}}_k}\left[ n \right],\forall k,n} \right\}$ represent the swarm trajectory and orientation matrices, respectively. In practice, there exist several constraints on ${\bf{Q}}$ and ${\bf{U}}$ \cite{zeng2026capacity}. 
 
 \subsubsection{Range interval constraint} 
 Denote by $r_{\min}$ and $r_{\max}$ the minimum and maximum ranges for users. The range interval constraint is 
 \begin{equation}\label{rangeIntervalCon}
 {r_{\min }} \le {r_k}\left[ n \right] \le {r_{\max }},\ \forall k,n.
 \end{equation}
 
 \subsubsection{Angle interval constraints}
 Denote by $0 \le \Theta  \le \frac{\pi }{2}$ and $0 \le \Phi  \le \frac{\pi }{2}$ the maximum elevation and azimuth angles for users. The elevation and azimuth angle interval constraints are respectively given by 
 \begin{equation}\label{elevationAngleCon}
 - \Theta  \le {\theta _k}\left[ n \right] \le \Theta,\ \forall k,n,
 \end{equation}
 \begin{equation}\label{azimuthAngleCon}
  - \Phi  \le {\phi _k}\left[ n \right] \le \Phi,\ \forall k,n.
 \end{equation}

 \subsubsection{Collision avoidance constraint}
 To guarantee the safe operation within the UAV swarm, the separation between any two UAV users should be no smaller than the minimum collision avoidance distance $d_{\min}$ at slot $n$, i.e.,
 \begin{equation}\label{collisionAvoidanceCon}
 \left\| {{{\bf{q}}_k}\left[ n \right] - {{\bf{q}}_{k'}}\left[ n \right]} \right\| \ge {d_{\min }},\ \forall k' < k,n.
 \end{equation}
 
 \subsubsection{Swarm cohesion constraint}
 To ensure that the UAV users are within the swarm, we have the following swarm cohesion constraint
 \begin{equation}\label{swarmCohesionCon}
 \left\| {{{\bf{q}}_k}\left[ n \right] - {{\bf{q}}_{k'}}\left[ n \right]} \right\| \le {d_{\max }},\ \forall k' < k,n,
 \end{equation}
 where ${d_{\max }} \ge {d_{\min }}$ represents the maximum allowable separation between any two UAV users to maintain the swarm formation.
 
 \subsubsection{Maximum speed constraint}
 Let $V_{\max}$ denote the maximum speed of UAV users, and ${{\tilde V}_{\max }} \triangleq {V_{\max }}{\delta _t}$. The maximum speed constraint is given by
 \begin{equation}\label{maxSpeedCon}
 \left\| {{{\bf{q}}_k}\left[ {n + 1} \right] - {{\bf{q}}_k}\left[ n \right]} \right\| \le {{\tilde V}_{\max }},\ \forall k,n = 0, \cdots ,N - 1.
 \end{equation}
 \subsubsection{Initial and final location constraints}
 Let ${{\bf{q}}_{I,k}}$ and ${{\bf{q}}_{F,k}}$ denote the initial and final locations of user $k$, we have 
 \begin{equation}\label{iniAndFinLocationCon}
 {{\bf{q}}_k}\left[ 0 \right] = {{\bf{q}}_{I,k}},\ {{\bf{q}}_k}\left[ N \right] = {{\bf{q}}_{F,k}},\ \forall k.
 \end{equation}

 \subsubsection{Rotation constraint}
 Let ${{\bf{\bar n}}_k}$ denote the normal vector of user $k$ in the local CCS, and the corresponding normal vector at slot $n$ in the global CCS is 
 ${{\bf{n}}_k}\left[ n \right] = {\bf{R}}\left( {{{\bf{u}}_k}\left[ n \right]} \right){{{\bf{\bar n}}}_k}$. To ensure that the BS lies within the effective radiation half-space of the UAV antenna array, we have 
 \begin{equation}\label{rotationCon}
 {\bf{n}}_k^T\left[ n \right]\left( { - {{\bf{d}}_k}\left[ n \right]} \right) \ge 0, \ \forall k,n.
 \end{equation}
 
 Note that benefiting from the elevated altitudes, UAVs are highly likely to establish the LoS links for aerial-to-ground/aerial channels \cite{zeng2019accessing}. The far-field channel from user $k$ to the BS at slot $n$ can be expressed as 
 \begin{equation}\label{userChannel}
 \begin{aligned}
 &{{{\bf{\tilde H}}}_k}\left( {{{\bf{q}}_k}\left[ n \right],{{\bf{u}}_k}\left[ n \right]} \right) = \frac{{\sqrt {{\beta _0}} }}{{{r_0}}}{e^{ - {\rm{j}}\frac{{2\pi }}{\lambda }{r_k}\left[ n \right]}} \times \\
 &\ \ \ \ \ \underbrace {\frac{{{r_0}}}{{{r_k}\left[ n \right]}}{{\bf{a}}_R}\left( {{\theta _k}\left[ n \right],{\phi _k}\left[ n \right]} \right){\bf{a}}_T^H\left( {{{\bf{q}}_k}\left[ n \right],{{\bf{u}}_k}\left[ n \right]} \right)}_{{{\bf{H}}_k}\left( {{{\bf{q}}_k}\left[ n \right],{{\bf{u}}_k}\left[ n \right]} \right)},
 \end{aligned}
 \end{equation}
 where ${\beta _0}$ represents the channel power gain at 1 meter, $r_0$ represents the reference range, ${{\bf{a}}_T}\left( {{{\bf{q}}_k}\left[ n \right],{{\bf{u}}_k}\left[ n \right] } \right)$ and ${{{\bf{a}}_R}\left( {{\theta _k}\left[ n \right],{\phi _k}\left[ n \right]} \right)}$ represent the transmit and receive array response vectors at slot $n$, respectively. In contrast to conventional transmit array response vectors that are associated with AoDs, the transmit array response vectors of UAV swarm users account for the variations in the effective AoDs caused by UAV movement and rotation, and thus depend on ${{\bf{q}}_k}\left[ n \right]$ and ${{\bf{u}}_k}\left[ n \right]$. Besides, the receive array response vectors depend on the elevation and azimuth AoAs, and thus are parameterized by $ {\theta _k}\left[ n \right]$ and ${\phi _k}\left[ n \right]$. For brevity, ${{{\bf{\tilde H}}}_k}\left( {{{\bf{q}}_k}\left[ n \right],{{\bf{u}}_k}\left[ n \right]} \right)$, ${{{\bf{H}}_k}\left( {{{\bf{q}}_k}\left[ n \right],{{\bf{u}}_k}\left[ n \right]} \right)}$, ${{\bf{a}}_T}\left( {{{\bf{q}}_k}\left[ n \right],{{\bf{u}}_k}\left[ n \right]} \right)$, and ${{{\bf{a}}_R}\left( {{\theta _k}\left[ n \right],{\phi _k}\left[ n \right]} \right)}$ are replaced by ${{{\bf{\tilde H}}}_k}\left[ n \right]$, ${{\bf{H}}_k}\left[ n \right]$, ${{\bf{a}}_{T,k}}\left[ n \right]$, and ${{\bf{a}}_{R,k}}\left[ n \right]$, respectively.
 
 Moreover, the receive array response vector with respect to (w.r.t.) user $k$ at slot $n$ is given by ${{\bf{a}}_{R,k}}\left[ n \right] = {{\bf{a}}_{R,k,y}}\left[ n \right] \otimes {{\bf{a}}_{R,k,z}}\left[ n \right]$, where 
 \begin{equation}
 {\small
 \begin{aligned}
 &{{\bf{a}}_{R,k,y}}\left[ n \right] = \left[ {1, \cdots ,{e^{{\rm{j}}\pi \left( {{m_{r,y}} - 1} \right)\cos {\theta _k}\left[ n \right]\sin {\phi _k}\left[ n \right]}}, \cdots ,} \right.\\
 &\ \ \ \ \ \ \ \ \ \ \ \ \ \ \ \ \ \ \ \ \ \ \ \ \ \ \ \ {\left. {{e^{{\rm{j}}\pi \left( {{M_{r,y}} - 1} \right)\cos {\theta _k}\left[ n \right]\sin {\phi _k}\left[ n \right]}}} \right]^T},
 \end{aligned}}
 \end{equation}
 \begin{equation}
  {\small
 \begin{aligned}
 {{\bf{a}}_{R,k,z}}\left[ n \right] = 
 {\left[ {1, \cdots ,{e^{{\rm{j}}\pi \left( {{m_{r,z}} - 1} \right)\sin {\theta _k}\left[ n \right]}}, \cdots ,{e^{{\rm{j}}\pi \left( {{M_{r,z}} - 1} \right)\sin {\theta _k}\left[ n \right]}}} \right]^T}.
 \end{aligned}}
 \end{equation}
 
 Denote by ${{\bf{\bar e}}_{k,x}}$, ${{\bf{\bar e}}_{k,y}}$, and ${{\bf{\bar e}}_{k,z}}$ the unit vectors along the $x$-, $y$-, and $z$-axes of the local CCS associated with user $k$, respectively. Then, their representations at slot $n$ in the global CCS are ${{\bf{e}}_{k,x}}\left[ n \right] = {\bf{R}}\left( {{{\bf{u}}_k}\left[ n \right]} \right){{\bf{\bar e}}_{k,x}}$, ${{\bf{e}}_{k,y}}\left[ n \right] = {\bf{R}}\left( {{{\bf{u}}_k}\left[ n \right]} \right){{{\bf{\bar e}}}_{k,y}}$, and ${{\bf{e}}_{k,z}}\left[ n \right] = {\bf{R}}\left( {{{\bf{u}}_k}\left[ n \right]} \right){{{\bf{\bar e}}}_{k,z}}$, respectively. The transmit array response vector of user $k$ at slot $n$ can be expressed as ${{\bf{a}}_{T,k}}\left[ n \right] = {{\bf{a}}_{T,k,x}}\left[ n \right] \otimes {{\bf{a}}_{T,k,y}}\left[ n \right]$, where
 \begin{equation}
 {\small
 \begin{aligned}
 {{\bf{a}}_{T,k,a}}\left[ n \right] {\hspace{-0.08cm}=} {\left[ {1, \cdots ,{e^{{\rm{j}}\pi \left( {{m_{t,a}} - 1} \right){\bf{d}}_k^T\left[ n \right]{{\bf{e}}_{k,a}}\left[ n \right]}}, \cdots ,{e^{{\rm{j}}\pi \left( {{M_{t,a}} - 1} \right){\bf{d}}_k^T\left[ n \right]{{\bf{e}}_{k,a}}\left[ n \right]}}} \right]^T},
 \end{aligned}}
 \end{equation}
 with $a \in \left\{ {x,y} \right\}$. With SIC, the sum-capacity at slot $n$ is
 \begin{equation}\label{sumCapacity}
 {\small
 \begin{aligned}
 C\left[ n \right] &= {\log _2}\left| {{\bf{I}} + \frac{1}{{{\sigma ^2}}}\sum\limits_{k = 1}^K {{{{\bf{\tilde H}}}_k}\left[ n \right]{{\bf{X}}_k}\left[ n \right]{\bf{\tilde H}}_k^H\left[ n \right]} } \right|\\
 & = {\log _2}\left| {{\bf{I}} + \frac{{{\beta _0}}}{{{\sigma ^2}r_0^2}}\sum\limits_{k = 1}^K {{{\bf{H}}_k}\left[ n \right]{{\bf{X}}_k}\left[ n \right]{\bf{H}}_k^H\left[ n \right]} } \right|\\
 & = {\log _2}\left| {{\bf{I}} + \frac{{{\beta _0}}}{{{\sigma ^2}r_0^2}}{\bf{X}}\left[ n \right]{{\bf{H}}^H}\left[ n \right]{\bf{H}}\left[ n \right]} \right|,
 \end{aligned}}
 \end{equation}
 where ${{\bf{H}}\left[ n \right]} \in {{\mathbb C}^{{M_r} \times K{M_t}}} \triangleq \left[ {{{\bf{H}}_1}\left[ n \right], \cdots ,{{\bf{H}}_K}\left[ n \right]} \right]$, ${{\bf{X}}\left[ n \right]} \in {{\mathbb C}^{K{M_t} \times K{M_t}}} \triangleq {\rm{blkdiag}}\left( {{{\bf{X}}_1}\left[ n \right], \cdots ,{{\bf{X}}_K}\left[ n \right]} \right)$. Let ${\bf{X}} \triangleq \left\{ {{{\bf{X}}_k}\left[ n \right],\forall k,n} \right\}$. We aim to maximize the average achievable sum-capacity over $N$ slots, by jointly optimizing the transmit covariance matrix ${\bf{X}}$, UAV swarm trajectory matrix ${\bf{Q}}$ and orientation matrix ${\bf{U}}$. The optimization problem can be formulated as (by dropping the constant term)
 \begin{equation}\label{optimizationProblem}
 {\small
 \begin{aligned}
 \mathop {\max }\limits_{{\bf{X}},{\bf{Q}},{\bf{U}}}&\ \sum\limits_{n = 1}^N {{{\log }_2}\left| {{\bf{I}} + \frac{{{\beta _0}}}{{{\sigma ^2}r_0^2}}{\bf{X}}\left[ n \right]{{\bf{H}}^H}\left[ n \right]{\bf{H}}\left[ n \right]} \right|} \\
 \mathrm{s.t.}&\ \eqref{rangeIntervalCon}-\eqref{rotationCon},\\
 &\ {{\bf{X}}_k}\left[ n \right] \succeq {\bf 0},\ \forall k,n,\\
 &\ {{\rm{Tr}}\left( {{{\bf{X}}_k}\left[ n \right]} \right) \le {P_k}},\ \forall k,n,
 \end{aligned}}
 \end{equation}
 where ${P_k}$ represents the transmit power of user $k$. Problem \eqref{optimizationProblem} is a non-convex optimization problem due to the intricate coupling among the optimization variables, and thus is difficult to be directly solved. 

\section{Capacity Characterization via UAV Swarm Formation Optimization}\label{sectionCapacityFormation}
 In this section, to gain useful insights, we first consider a relaxed problem of \eqref{optimizationProblem}, namely, UAV swarm static formation optimization problem, where the transmit covariance matrix, the locations and orientations of UAV swarm users are optimized to maximize the sum-capacity, without considering the UAVs' prescribed initial and final locations, and the associated transition trajectories. Thus, problem \eqref{optimizationProblem} is reduced to 
\par
\begingroup
\small
\setlength{\jot}{2pt}
 \begin{subequations}\label{problemForm}
 \begin{align}
 \mathop {\max }\limits_{\left\{ {{{\bf{X}}_k},{{\bf{q}}_k},{{\bf{u}}_k}} \right\}_{k = 1}^K} &\ {\log _2}\left| {{\bf{I}} + \frac{{{\beta _0}}}{{{\sigma ^2}r_0^2}}{\bf{X}}{{\bf{H}}^H}{\bf{H}}} \right| \label{problemFormObj}\\
 \mathrm{s.t.}&\ {r_{\min }} \le {r_k} \le {r_{\max }},\ \forall k,\label{problemFormC1}\\
 &\ - \Theta  \le {\theta _k} \le \Theta ,\ \forall k,\label{problemFormC2}\\
 &\ - \Phi  \le {\phi _k} \le \Phi ,\ \forall k,\label{problemFormC3}\\
 &\ \left\| {{{\bf{q}}_k} - {{\bf{q}}_{k'}}} \right\| \ge {d_{\min }},\ \forall k' < k,\label{problemFormC4}\\
 &\ \left\| {{{\bf{q}}_k} - {{\bf{q}}_{k'}}} \right\| \le {d_{\max }},\ \forall k' < k,\label{problemFormC5}\\
 &\ {\bf{n}}_k^T\left( { - {{\bf{d}}_k}} \right) \ge 0, \ \forall k,\label{problemFormC6}\\
 &\ {{\bf{X}}_k} \succeq {\bf 0},\ \forall k,\label{problemFormC7}\\
 &\ {{\rm{Tr}}\left( {{{\bf{X}}_k}} \right) \le {P_k}},\ \forall k.\label{problemFormC8}
 \end{align}
 \end{subequations}
 \endgroup

\subsection{Capacity Characterization}
 In this subsection, we investigate the capacity characterization for MU-MIMO UAV swarm communication. Specifically, we define the following optimization problem 
 \begin{equation}\label{problemFormOrtho}
 \begin{aligned}
 \mathop {\max }\limits_{\left\{ {{{\bf{X}}_k},{{\bf{q}}_k},{{\bf{u}}_k}} \right\}_{k = 1}^K} &\ \sum\limits_{k = 1}^K {{{\log }_2}\left| {{\bf{I}} + \frac{{{\beta _0}}}{{{\sigma ^2}r_0^2}}{{\bf{X}}_k}{\bf{H}}_k^H{{\bf{H}}_k}} \right|}\\
 {\rm{s.t.}}&\ \eqref{problemFormC1}-\eqref{problemFormC8}.\\
 \end{aligned}
 \end{equation}
 
 It is worth noting that \eqref{problemFormOrtho} differs from \eqref{problemForm} in the objective function. Specifically, the objective function of \eqref{problemFormOrtho} represents the sum of the individual point-to-point MIMO capacities of the $K$ users, which serves as an upper bound on the sum-capacity in \eqref{problemForm}. This upper bound is tight when the users' channels are mutually orthogonal. By contrast, the objective function of \eqref{problemForm} characterizes the sum-capacity of an MU-MIMO channel, which explicitly takes into account the coupling among the channels of $K$ users. 
 
 Let $C^{\star}$ represent the optimal objective value of problem \eqref{problemFormOrtho}. By following procedures similar to those in \cite{zeng2026capacity}, it can be verified that $C = {\log _2}\left| {{\bf{I}} + \frac{{{\beta _0}}}{{{\sigma ^2}r_0^2}}{\bf{X}}{{\bf{H}}^H}{\bf{H}}} \right| \le C^{\star}$. 
 Moreover, the upper bound is tight if and only if there exists a solution $\left( {{{\bf{Q}}^{\star}},{{\bf{U}}^{\star}}} \right)$ satisfying the following orthogonal conditions
 \begin{equation}\label{orthogonalCondition}
 {\bf{H}}_k^H{{\bf{H}}_{k'}} = {\bf{0}},\ k' \ne k.
 \end{equation}
 
 \begin{lemma}\label{orthogonalConditionlemma}
 The orthogonal condition \eqref{orthogonalCondition} holds if and only if 
 \begin{equation}\label{receiveOrthogonal}
 {\bf{a}}_{R,k}^H{{\bf{a}}_{R,k'}} = 0,\ k' \ne k.
 \end{equation}
 \end{lemma}

 \begin{IEEEproof}
 Please refer to Appendix \ref{proofOfOrthogonalConditionlemma}.
 \end{IEEEproof}

 Lemma~\ref{orthogonalConditionlemma} shows that under the LoS-dominated channel condition, the orthogonality among UAV user channels is determined by the receive array response vectors observed by the BS, while is independent of their transmit array response vectors. Moreover, the channel orthogonality only depends on the elevation and azimuth angles of users, i.e., $\left\{ {{\theta _k},{\phi _k}} \right\}$, irrespective of their ranges $\left\{ {{r_k}} \right\}$ and orientations $\left\{ {{{\bf{u}}_k}} \right\}$. 
 
 In the following, we focus on problem \eqref{problemFormOrtho}. Note that under the far-field LoS-dominated channel, the MIMO channel of each user is rank one, and thus the single data stream transmission is considered, i.e., ${{\bf{x}}_k} = {{\bf{w}}_k}{s_k}$, where ${{{\bf{w}}_k}}$ and ${s_k}\sim {\cal CN}\left( {0,1} \right)$ represent the transmit beamforming and information-bearing symbol of user $k$, respectively. By substituting ${{\bf{x}}_k}$ into the objective function of \eqref{problemFormOrtho}, the objective function can be expressed as 
 \begin{equation}\label{sumCapacityOrthogonal2}
 \begin{aligned}
 &\sum\limits_{k = 1}^K {{{\log }_2}\left( {1 + \frac{{{\beta _0}}}{{{\sigma ^2}r_0^2}}{{\left\| {{{\bf{H}}_k}{{\bf{w}}_k}} \right\|}^2}} \right)}\\
 & = \sum\limits_{k = 1}^K {{{\log }_2}\left( {1 + \frac{{{\beta _0}}}{{{\sigma ^2}r_k^2}}{{\left\| {{{\bf{a}}_{R,k}}} \right\|}^2}{{\left| {{\bf{w}}_k^H{{\bf{a}}_{T,k}}} \right|}^2}} \right)} \\
 & = \sum\limits_{k = 1}^K {{{\log }_2}\left( {1 + \frac{{{\beta _0}}}{{{\sigma ^2}r_k^2}}{M_r}{{\left| {{\bf{w}}_k^H{{\bf{a}}_{T,k}}} \right|}^2}} \right)}.
 \end{aligned}
 \end{equation}

 It can be verified that the optimal transmit beamforming is the simple MRT beamforming, i.e., ${\bf{w}}_k^ \star  = \sqrt {{P_k}} \frac{{{{\bf{a}}_{T,k}}}}{{\left\| {{{\bf{a}}_{T,k}}} \right\|}} = \sqrt {{P_k}/{M_t}} {{\bf{a}}_{T,k}}$, where we have used the property $\left\| {{{\bf{a}}_{T,k}}} \right\| = \sqrt {M_t} $ under the far-field uniform plane wave (UPW) model. Then, \eqref{sumCapacityOrthogonal2} is reduced to $ \sum\nolimits_{k = 1}^K {{{\log }_2}( {1 + \frac{{{P_k}{\beta _0}}}{{{\sigma ^2}r_k^2}}{M_r}{M_t}} )}$. This indicates that under the far-field LoS-dominated channel condition, when the transmit beamforming is aligned with the transmit array response vector, the resulting objective value is independent of the orientations. Moreover, since a feasible orientation can always be selected to satisfy \eqref{problemFormC6}, the variables of UAV swarm orientations are omitted in the following. 
 
 Furthermore, by temporarily neglecting the collision avoidance and swarm cohesion constraints, i.e., \eqref{problemFormC4} and \eqref{problemFormC5}, we consider the following relaxed problem of \eqref{problemFormOrtho}
 \begin{equation}\label{problemFormOrthoRelax}
 \begin{aligned}
  \mathop {\max }\limits_{\left\{ {{r_k},{\theta _k},{\phi _k}} \right\}_{k = 1}^K}& \sum\limits_{k = 1}^K {{{\log }_2}\left( {1 + \frac{{{P_k}{\beta _0}}}{{{\sigma ^2}r_k^2}}{M_r}{M_t}} \right)}\\
  \mathrm{s.t.}&\ \eqref{problemFormC1}-\eqref{problemFormC3}
 \end{aligned}
 \end{equation}
 
 A closer look at \eqref{problemFormOrthoRelax} shows that the objective function is independent of user direction, and thus any user range with ${r_k} = r_{\min}$, $\forall k$, while its direction satisfying \eqref{problemFormC2} and \eqref{problemFormC3} can achieve the maximum sum-capacity. In the following, we aim to find the user directions that achieve the orthogonal condition \eqref{orthogonalCondition} and satisfy the angle interval constraints, which yields the following feasibility problem 
 \begin{equation}\label{problemOrthoEqui}
 \begin{aligned}
 {\rm{Find}}&\ \left\{ {{\theta _k},{\phi _k}} \right\}_{k = 1}^K \\
 \mathrm{s.t.}&\ {\bf{a}}_{R,k}^H{{\bf{a}}_{R,k'}} = 0,\ \forall k \ne k',\\
 &\ \eqref{problemFormC2}-\eqref{problemFormC3}. 
 \end{aligned}
 \end{equation}

 Let $\bar \Theta  \triangleq \sin \Theta $ and $\bar \Phi  \triangleq \sin \Phi $. Based on the results revealed in \cite{zeng2026capacity}, the orthogonal elevation angles are given by 
 \begin{equation}\label{orthogonalElevationAngles}
 {{\bar \theta }_l} \triangleq \sin {\theta _l} = \frac{{2l}}{{{M_{r,z}}}},\ l \in {\cal I}, 
 \end{equation}
 where 
 \begin{equation}\label{orthogonalElevationAnglesSet}
 {\cal I} =  \left\{ \begin{aligned}
 &\left\{ {0, \pm 1, \cdots , \pm \left( {\frac{{{M_{r,z}}}}{2} - 1} \right),\frac{{{M_{r,z}}}}{2}} \right\},\\
 &\ \ \ \ \ \ \ \ \ \ \ \ \ \ \ \ \ \ \ \ \ \ \ \ {\rm if}\ \bar \Theta  = 1\ {\rm and}\ {M_{r,z}}\ {\rm is\ even},\\
 &\left\{ {0, \pm 1, \cdots , \pm \left\lfloor {\frac{{{M_{r,z}}\bar \Theta }}{2}} \right\rfloor } \right\},\ {\rm otherwise}.
 \end{aligned} \right.
 \end{equation}
 Moreover, for any given ${\theta _l}$, the orthogonal azimuth angles are given by
 \begin{equation}\label{orthogonalAzimuthAngles}
 {\bar \phi _i} \triangleq  \sin {\phi _i} = \frac{{2i}}{{{M_{r,y}}\cos {\theta _l}}},
 \end{equation}
 where 
 \begin{equation}\label{orthogonalAzimuthAnglesSet}
 i \in  \left\{ \begin{aligned}
 &\left\{ {0, \pm 1, \cdots , \pm \left( {\frac{{{M_{r,y}}}}{2} - 1} \right),\frac{{{M_{r,y}}}}{2}} \right\},\\
 &\ \ \ \ \ \ \ \ \ \ \ \ \ \  {\rm if}\ {\theta_l} = 0\ {\rm and}\ \bar \Phi  = 1\ {\rm and}\ {M_{r,y}}\ {\rm is\ even},\\
 &\left\{ {0, \pm 1, \cdots , \pm \left\lfloor {\frac{{\bar \Phi {M_{r,y}}\cos {\theta _l}}}{2}} \right\rfloor } \right\},\ {\rm otherwise}.
 \end{aligned} \right.
 \end{equation}
 Note that when ${\theta _l} = \pi /2$, only $i=0$ is retained and we simply set ${{\bar \phi }_0} = 0$.

 With \eqref{orthogonalElevationAngles}-\eqref{orthogonalAzimuthAnglesSet}, the total number of orthogonal user directions is given by 
 \begin{equation}
  {D_{{\rm{ortho}}}} = \sum\limits_{l \in {\cal I}} {\min \left( {{M_{r,y}},2\left\lfloor {\frac{{\bar \Phi {M_{r,y}}\cos {\theta _l}}}{2}} \right\rfloor  + 1} \right)}. 
 \end{equation}
 
 \begin{theorem}\label{orthogonalCapacitytheorem}
 For an MU-MIMO communication system, where the BS and each of the $K$ UAV users are equipped with $M_r$ and $M_t$ antennas, respectively, and each UAV user can freely adjust its location within the region specified by $\left[ {{r_{\min }},{r_{\max }}} \right] \times \left[ { - \Theta ,\Theta } \right] \times \left[ { - \Phi ,\Phi } \right]$ without considering the collision avoidance and swarm cohesion constraints, if $K \le {D_{{\rm{ortho}}}}$, the maximum sum-capacity is given by 
 \begin{equation}\label{maximumSumCapacity}
 {C^{\star}} = \sum\limits_{k = 1}^K {{{\log }_2}\left( {1 + \frac{{{P_k}{\beta _0}}}{{{\sigma ^2}r_{\min }^2}}{M_r}{M_t}} \right)}.
 \end{equation}
 \end{theorem}

 \begin{IEEEproof}
 Recall that under the orthogonal conditions \eqref{orthogonalCondition}, or equivalently \eqref{receiveOrthogonal}, the MU-MIMO sum-capacity equals the sum of the individual point-to-point MIMO capacities. Thus, when there exist ${D_{{\rm{ortho}}}} \ge K$ orthogonal user directions in the specified region, the maximum sum-capacity in \eqref{maximumSumCapacity} can be achieved by placing all users at the range $r_{\min}$ and choosing their directions according to \eqref{orthogonalElevationAngles}-\eqref{orthogonalAzimuthAnglesSet}.
 \end{IEEEproof}
 
 It is observed from \eqref{maximumSumCapacity} that by properly adjusting the user locations such that their channels are mutually orthogonal, each user can reap the full beamforming gain ${M_r}{M_t}$, which is jointly contributed by the $M_t$-antenna transmit array at the UAV user and $M_r$-antenna array at the BS. This result is quite appealing since no additional complicated IUI mitigation techniques are required. 
 Besides, compared to the case of single-antenna UAV user in \cite{zeng2026capacity}, the beamforming gain is enlarged by a factor of $M_t$, as expected. 

\subsection{Capacity Maximization}
 Next, we study the general scenario by relaxing the orthogonal conditions \eqref{orthogonalCondition} or \eqref{receiveOrthogonal}, and taking into account the practical collision avoidance and swarm cohesion constraints. Specifically, with ${{\bf{x}}_k} = {{\bf{w}}_k}{s_k}$, the sum-capacity can be explicitly expressed as 
 \begin{equation}\label{sumCapacitySingleStream}
 \begin{aligned}
 C  &= {\log _2}\left| {{\bf{I}} + \frac{{{\beta _0}}}{{{\sigma ^2}r_0^2}}\sum\limits_{k = 1}^K {{{\bf{H}}_k}{{\bf{w}}_k}{\bf{w}}_k^H{\bf{H}}_k^H} } \right|\\
 & = {\log _2}\left| {{\bf{I}} + \sum\limits_{k = 1}^K {\frac{{{\beta _0}}}{{{\sigma ^2}r_k^2}}{{\left| {{\bf{a}}_{T,k}^H{{\bf{w}}_k}} \right|}^2}{{\bf{a}}_{R,k}}{\bf{a}}_{R,k}^H} } \right|.
 \end{aligned}
 \end{equation}

 \begin{lemma}\label{SICMRTlemma}
 The optimal transmit beamforming to maximize \eqref{sumCapacitySingleStream} is the MRT beamforming ${\bf{w}}_k^ \star = \sqrt {{P_k}/{M_t}} {{\bf{a}}_{T,k}}$.
 \end{lemma}

 \begin{IEEEproof}
 Please refer to Appendix \ref{proofOfSICMRTlemma}.
 \end{IEEEproof}

 Lemma~\ref{SICMRTlemma} shows that the MRT beamforming remains optimal even when the channels of the UAV users are non-orthogonal or the interplay among UAV users is taken into account. Such a result simplifies the UAV swarm orientation matrix design. By substituting ${\bf{w}}_k^ \star = \sqrt {{P_k}/{M_t}} {{\bf{a}}_{T,k}}$ into \eqref{sumCapacitySingleStream}, and with ${{\bf{q}}_k} = {r_k}{\bf{d}}_k$, problem \eqref{problemForm} can be equivalently transformed into 
 \begin{equation}\label{OptimizationProblemSIC1}
	\begin{aligned}
        \mathop {\max }\limits_{\left\{ {{r_k},{\theta _k},{\phi _k}} \right\}_{k = 1}^K}& {\log _2}\left| {{\bf{I}} + {M_t}\sum\limits_{k = 1}^K {\frac{{{P_k}{\beta _0}}}{{{\sigma ^2}r_k^2}}{{\bf{a}}_{R,k}}{\bf{a}}_{R,k}^H} } \right|\\
		\mathrm{s.t.}&\ \eqref{problemFormC1}-\eqref{problemFormC5}.
	\end{aligned}
\end{equation}
 
 Problem \eqref{OptimizationProblemSIC1} can be solved via the alternating optimization algorithm, where the UAV swarm range $\left\{ {{r_k}} \right\}$ and direction $\left\{ {{\theta _k},{\phi _k}} \right\}$ are alternately optimized until convergence. The details can be found in \cite{zeng2026capacity} and are omitted for brevity. 

\section{Trajectory Optimization for Minimizing UAV Swarm Transition Time}\label{sectionTimeTrajectory}
 With the optimized UAV swarm formation obtained in Section~\ref{sectionCapacityFormation}, we study the minimum transition time required for the UAV swarm to move from the prescribed initial locations to final locations via this formation. In particular, minimizing this transition time will increase the time available for communication at the optimized formation, thus facilitating the improvement of the average achievable sum-capacity.
 
\begin{figure}[!t]
 \centering
 \centerline{\includegraphics[width=3.0in,height=1.62in]{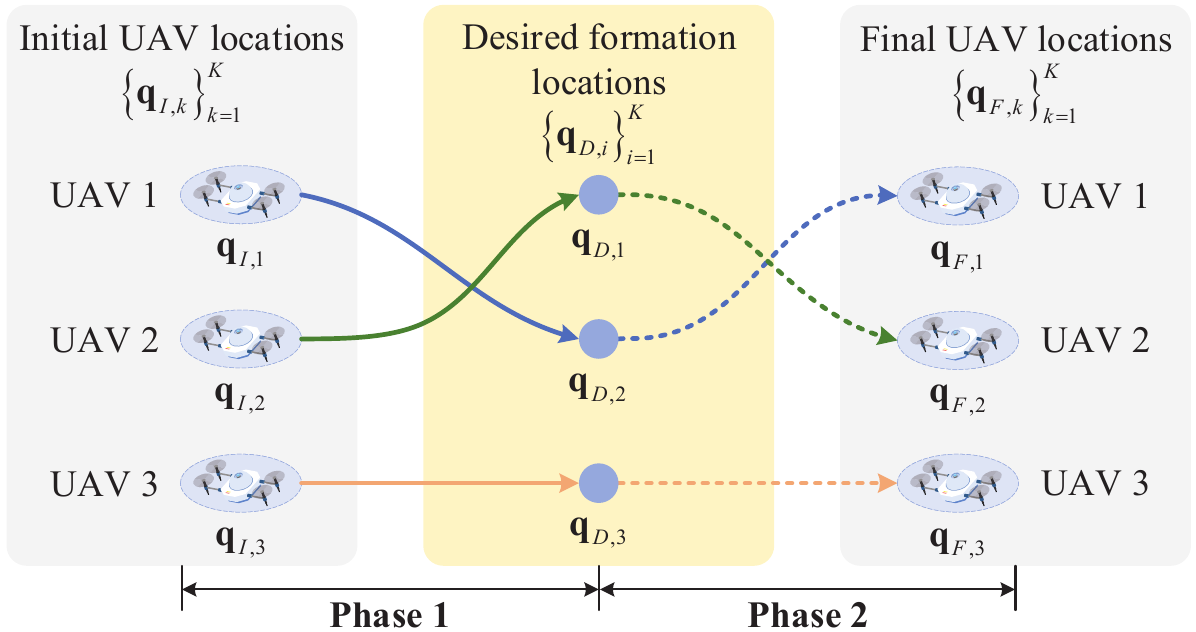}}
 \caption{An illustration of the desired formation location assignment and the resulting two-phase transition with $K= 3$, where ${b_{1,2}} = 1$, ${b_{2,1}} = 1$, and ${b_{3,3}} = 1$, respectively.}
 \label{fig:illustrationofMapping}
 \end{figure}

 Denote by $\left\{ {{{\bf{q}}_{D,i}}} \right\}_{i = 1}^K$ the UAV locations that form the swarm formation obtained in Section~\ref{sectionCapacityFormation}. We introduce the binary indicator variables ${b_{k,i}} \in \left\{ {0,1} \right\}$, $\forall k,i \in {\cal K}$, where ${b_{k,i}} =1$ means that UAV user $k$ is assigned to the desired location $i$, and ${b_{k,i}} = 0$ otherwise, as illustrated in Fig.~\ref{fig:illustrationofMapping}. Then, we have $\sum\nolimits_{i = 1}^K {{b_{k,i}}}  = 1$, $\forall k \in {\cal K}$, and $\sum\nolimits_{k = 1}^K {{b_{k,i}}}  = 1$, $\forall i \in {\cal K}$. Accordingly, the desired formation location assigned to UAV $k$ is $ \sum\nolimits_{i = 1}^K {{b_{k,i}}{{\bf{q}}_{D,i}}} $. Moreover, the transition process consists of two phases. In phase 1, the UAV swarm moves from the initial locations to the assigned desired locations, and in phase 2, the UAV swarm departs from the desired locations to the final locations. Let $N_1$ and $N_2$ denote the numbers of slots corresponding to the two phases, respectively, with ${N_1},{N_2} \in {\mathbb N}$. Thus, the transition time minimization problem is equivalently formulated as 
\begin{subequations}\label{problemTime}
	\begin{align}
        \ \ \ \ \ &\mathop {\min }\limits_{\left\{ {{{\bf{q}}_k}\left[ n \right],\forall k,n} \right\},\left\{ {{b_{k,i}},\forall k,i} \right\},N_1,N_2}\  N_1 + N_2\\
		\mathrm{s.t.}\  
		& {{\bf{q}}_k}\left[ 0 \right] = {{\bf{q}}_{I,k}},\ \forall k, \label{problemTimeC1}\\
        & {{\bf{q}}_k}\left[ {{N_1}} \right] = \sum\limits_{i = 1}^K {{b_{k,i}}{{\bf{q}}_{D,i}}},\ \forall k,\label{problemTimeC2}\\ 
		& {{\bf{q}}_k}\left[ {{N_1} + {N_2}} \right] = {{\bf{q}}_{F,k}},\ \forall k, \label{problemTimeC3}\\
		&  \sum\limits_{i = 1}^K {{b_{k,i}}}  = 1,\ \forall k, \label{problemTimeC4}\\
		&  \sum\limits_{k = 1}^K {{b_{k,i}}}  = 1,\ \forall i, \label{problemTimeC5}\\
		&  {b_{k,i}} \in \left\{ {0,1} \right\},\ \forall k,i,
\label{problemTimeC6}\\
        &  {r_{\min }} \le {r_k}\left[ n \right] \le {r_{\max }},\ \forall k,n,\label{problemTimeC7}\\
        &  - \Theta  \le {\theta _k}\left[ n \right] \le \Theta,\ \forall k,n,\label{problemTimeC8}\\
        &  - \Phi  \le {\phi _k}\left[ n \right] \le \Phi,\ \forall k,n,\label{problemTimeC9}\\
		&  \left\| {{{\bf{q}}_k}\left[ {n + 1} \right] - {{\bf{q}}_k}\left[ n \right]} \right\| \le {{\tilde V}_{\max }}, \notag\\
        & \ \ \ \ \ \ \ \ \ \ \ \ \ \ \ \ \  \forall k,n = 0, \cdots ,N_1 + N_2 - 1,
\label{problemTimeC10}\\
		& {\left\| {{{\bf{q}}_k}\left[ n \right] - {{\bf{q}}_{k'}}\left[ n \right]} \right\|^2} \ge d_{\min }^2,\ \forall k, k'< k,n,\label{problemTimeC11}\\
		& {\left\| {{{\bf{q}}_k}\left[ n \right] - {{\bf{q}}_{k'}}\left[ n \right]} \right\|^2} \le d_{\max }^2,\ \forall k, k'< k,n.
\label{problemTimeC12}
	\end{align}
\end{subequations} 
  
 Problem \eqref{problemTime} is a mixed-integer non-convex optimization problem due to the integer variables $N_1$, $N_2$, and $\left\{ {{b_{k,i}}} \right\}$, together with the non-convex constraints \eqref{problemTimeC11}, which render the problem challenging to be tackled generally. To this end, we propose an efficient two-stage solution that decouples the desired formation location assignment and UAV swarm trajectory optimization. 
  
\subsection{Stage 1: Desired Formation Location Assignment}
 In the first stage, we study the desired formation location assignment problem, by temporarily ignoring the intermediate trajectory constraints. 
 
 Denote by $\Pi$ the set of all permutations of $\left\{ {1, \cdots ,K} \right\}$. For example, when $K =3$, the set is $\Pi  = \left\{ {\left( {1,2,3} \right),\left( {1,3,2} \right),} \right.$ $\left. {\left( {2,1,3} \right),\left( {2,3,1} \right),\left( {3,1,2} \right),\left( {3,2,1} \right)} \right\}$. Let $\pi \left( k \right)$ denote the index of the formation point assigned to UAV user $k$. Besides, the arrival and departure distances associated with assigning UAV $k$ to desired location ${{{\bf{q}}_{D,i}}}$ are $r_{k,i}^I = \left\| {{{\bf{q}}_{D,i}} - {{\bf{q}}_{I,k}}} \right\|$ and $r_{k,i}^F = \left\| {{{\bf{q}}_{F,k}} - {{\bf{q}}_{D,i}}} \right\|$, respectively. When all UAV users move at the maximum speed ${V_{\max }}$, the minimum numbers of time slots required by UAV $k$ that is assigned to desired location ${{{\bf{q}}_{D,i}}}$ in phases 1 and 2 are ${\tilde r}_{k,i}^I = \lceil {r_{k,i}^I/{{\tilde V}_{\max }}} \rceil $ and ${\tilde r}_{k,i}^F = \lceil {r_{k,i}^F/{{\tilde V}_{\max }}} \rceil $, respectively. For any given assignment $\pi$, the minimum completion time in each phase is governed by the UAV that requires the largest number of time slots, i.e., ${N_1}\left( \pi  \right) = \mathop {\max }\limits_{k \in {\cal K}} {\tilde r}_{k,\pi \left( k \right)}^I$ and ${N_2}\left( \pi  \right) = \mathop {\max }\limits_{k \in {\cal K}} {\tilde r}_{k,\pi \left( k \right)}^F$. Thus, by temporarily ignoring the intermediate trajectory constraints, we obtain the following relaxed problem
 \begin{equation}\label{bottleneckAssignment}
 \mathop {\min }\limits_{\pi  \in \Pi } \left( {\mathop {\max }\limits_{k \in {\cal K}} {\tilde r}_{k,\pi \left( k \right)}^I + \mathop {\max }\limits_{k \in {\cal K}} {\tilde r}_{k,\pi \left( k \right)}^F} \right).
 \end{equation}
 
 Note that problem \eqref{bottleneckAssignment} is not a standard bottleneck matching problem, since the objective function involves the sum of two bottleneck terms. In particular, the optimal assignment scheme can be obtained by searching over all $K!$  permutations. In the following, we propose an efficient bipartite matching-based solution. Specifically, for given two non-negative integer thresholds ${\xi _1}$ and ${\xi _2}$, we construct a bipartite graph ${\cal G}\left( {{\xi _1},{\xi _2}}  \right) = \left( {{\cal U},{\cal V}, {\cal E}\left( {{\xi _1},{\xi _2}} \right)} \right)$, where ${\cal U} = \left\{ {{u_1}, \cdots ,{u_K}} \right\}$ and ${\cal V} = \left\{ {{v_1}, \cdots ,{v_K}} \right\} $ denote the UAV vertex set and desired formation location vertex set, respectively. Moreover, an edge $\left({u_k,v_i}\right) \in {\cal E}\left({{\xi _1},{\xi _2}} \right)$ exists if and only if ${\tilde r}_{k,i}^I \le {\xi _1}$ and ${\tilde r}_{k,i}^F \le {\xi _2}$, which indicates that UAV $k$ can reach the desired location ${{{\bf{q}}_{D,i}}}$ from its initial location within ${\xi _1}$ time slots, and then reach the final location from ${{{\bf{q}}_{D,i}}}$ within ${\xi _2}$ time slots. It then follows that a threshold pair $\left( {{\xi _1},{\xi _2}} \right)$ is feasible if and only if ${\cal G}\left( {{\xi _1},{\xi _2}}  \right) $ admits a perfect matching \cite{asratian1998bipartite}, and problem \eqref{bottleneckAssignment} can be solved by finding the feasible threshold pair that minimizes ${{\xi _1}+ {\xi _2}}$, such that ${\cal G}\left( {{\xi _1},{\xi _2}}  \right)$ admits a perfect matching.
 
 Furthermore, we define the candidate sets ${{\tilde {\cal R}}_I} = \{ {{\tilde r}_{k,i}^I,\forall k,i} \}$ and ${{\tilde {\cal R}}_F} = \{ {{\tilde r}_{k,i}^F,\forall k,i} \}$, where only the distinct elements are retained and sorted in an ascending order. The edge set of ${\cal G}\left( {{\xi _1},{\xi _2}}  \right)$ changes only when $\xi_1$ or $\xi_2$ takes a value in the corresponding candidate set, and thus it follows that the optimal solution $\xi _1^{\star} \in {{\tilde {\cal R}}_I}$ and $\xi _2^{\star} \in {{\tilde {\cal R}}_F}$. For any given ${\xi _1} \in {{\tilde {\cal R}}_I}$, the minimum feasible threshold in phase 2 is ${\xi _{2,\min }}\left( {{\xi _1}} \right) = \min \{ {{\xi _2} \in {{\tilde {\cal R}}_F}: {\cal G}\left( {{\xi _1},{\xi _2}} \right) {\rm admits\ a\ perfect\ matching}} \}$. Note that when ${\cal G}\left( {{\xi _1},{\xi _2}} \right)$ admits a perfect matching, the increase in $\xi_2$ only adds additional edges while does not impact the matching. Thus, ${\xi _{2,\min }}\left( {{\xi _1}} \right)$ can be found via the binary search over the set ${{\tilde {\cal R}}_F} = \{ {{\tilde r}_{k,i}^F,\forall k,i} \}$, and feasibility of the threshold pair can be efficiently determined by the standard bipartite matching algorithm, e.g., Hopcroft-Karp algorithm \cite{asratian1998bipartite}. 
 After obtaining ${\xi _{2,\min }}\left( {{\xi _1}} \right)$ for given $\xi_1$, the optimal threshold in phase 1 is given by 
 \begin{equation}
 \xi _1^{\star} = \arg \mathop {\min }\limits_{{\xi _1} \in {{\tilde {\cal R}}_I}} \left( {{\xi _1} + {\xi _{2,\min }}\left( {{\xi _1}} \right)} \right),
 \end{equation}
 and the corresponding threshold in phase 2 is $\xi _2^{\star} = {\xi _{2,\min }}\left( {\xi _1^{\star}} \right)$. Based on ${{\cal G}\left( {{\xi _1^{\star}},{\xi _2^{\star}}} \right)}$, the corresponding assignment $\pi ^{\star}$ can be obtained. 
 
 We summarize the main procedures in Algorithm~\ref{alg1}. The computational complexity is ${\cal O}( {| {{{\tilde {\cal R}}_I}} |\log | {{{\tilde {\cal R}}_F}} |{K^2}\sqrt K })$, 
 which can significantly reduce the complexity as compared to the exhaustive search with the complexity ${\cal O}(KK!)$, especially when $K$ is relatively large. 
 
\begin{algorithm}[t]
 \caption{Joint Two-Phase Bottleneck Matching-Based Desired Formation Location Assignment Algorithm}
 \label{alg1}
 \begin{algorithmic}[1]
 \STATE \textbf{Input:} The initial, desired, and final UAV swarm locations $\left\{ {{{\bf{q}}_{I,k}}} \right\}_{k = 1}^K$, $\left\{ {{{\bf{q}}_{D,i}}} \right\}_{i = 1}^K$, and $\left\{ {{{\bf{q}}_{F,k}}} \right\}_{k = 1}^K$, respectively.
 \STATE Construct the candidate sets ${{\tilde {\cal R}}_I}$ and ${{\tilde {\cal R}}_F}$, respectively.
 \STATE Initialize $\xi _1^{\star} = \max {{\tilde {\cal R}}_I}$, $\xi _2^{\star} = \max {{\tilde {\cal R}}_F}$, and $J = \xi _1^{\star} + \xi _2^{\star}$.
 \STATE \textbf{for} ${\xi _1} \in {{\tilde {\cal R}}_I}$ \textbf{do}
 \STATE \quad \textbf{if} ${\cal G}( {{\xi _1},\max {{\tilde {\cal R}}_F}} )$ admits no perfect matching  
 \STATE \quad \quad \textbf{continue}
 \STATE \quad \textbf{end if}
 \STATE \quad  Obtain the minimum feasible ${\xi _2} \in {{\tilde {\cal R}}_F}$ via the binary\\
 \quad  search, where the feasibility is determined by checking\\
 \quad  whether ${\cal G}\left( {\xi_1, \xi_2}  \right)$ admits a perfect matching.
 \STATE \quad \textbf{if} ${\xi _1} + {\xi _2} < J$
 \STATE \quad \quad $J = {\xi _1} + {\xi _2}$, $\xi _1^{\star} = {\xi _1}$, and $\xi _2^{\star} = {\xi _2}$.
 \STATE \quad \textbf{end if}
 \STATE \textbf{end for}
 \STATE Construct ${\cal G}\left( {\xi_1^{\star},\xi_2^{\star} } \right)$ and obtain the corresponding perfect matching, and then recover the optimal formation location assignment $\pi ^{\star}$ for problem \eqref{bottleneckAssignment}.
 \STATE \textbf{Output:} The optimal threshold pair $\left({\xi_1^{\star},\xi_2^{\star} } \right)$ and the corresponding assignment $\pi ^{\star}$. 
 \end{algorithmic}
 \end{algorithm}

 It is worth mentioning that the bottleneck matching-based desired formation location assignment algorithm provides a lower bound on the transition time, i.e., $\left( {\xi _1^{\star} + \xi _2^{\star}} \right){\delta _t}$, corresponding to ${\xi _1^{\star} + \xi _2^{\star}}$ time slots, since the desired formation location assignment in stage 1 is obtained without explicitly taking into account some trajectory constraints. Next, with the obtained assignment $\pi ^{\star}$, we optimize the UAV trajectory with the trajectory constraints considered in stage 2.

\subsection{Stage 2: UAV Swarm Trajectory Optimization}\label{subSectionStage2TrajectoryOptimization}
 In stage 2, the UAV swarm trajectory optimization is considered with the obtained desired formation location assignment, where the UAV swarm trajectory in the two phases can be decoupled. The two sub-problems are respectively given by 
 \begin{equation}\label{problemTimePhase1}
 \begin{aligned}
        \ \ \ \ \ &\mathop {\min }\limits_{\left\{ {{{\bf{q}}_k}\left[ n \right],\forall k,n} \right\},N_1}\  N_1\\
		\mathrm{s.t.}\  
		& {{\bf{q}}_k}\left[ 0 \right] = {{\bf{q}}_{I,k}},\ \forall k, \\
		& {{\bf{q}}_k}\left[ N_1 \right] = {\bf{q}}_{D,{\pi ^{\star}}\left( k \right)},\ \forall k, \\
        & \eqref{problemTimeC7}-\eqref{problemTimeC9},\\
		&  \left\| {{{\bf{q}}_k}\left[ {n + 1} \right] - {{\bf{q}}_k}\left[ n \right]} \right\| \le {{\tilde V}_{\max }},\ \forall k,n = 0, \cdots ,N_1 - 1,\\
		& \eqref{problemTimeC11}-\eqref{problemTimeC12},
\end{aligned}
\end{equation} 
  \begin{equation}\label{problemTimePhase2}
	\begin{aligned}
        \ \ \ \ \ &\mathop {\min }\limits_{\left\{ {{{\bf{q}}_k}\left[ n \right],\forall k,n} \right\},N_2}\  N_2\\
		\mathrm{s.t.}\  
		& {{\bf{q}}_k}\left[ 0 \right] = {\bf{q}}_{D,{\pi ^{\star}}\left( k \right)},\ \forall k,\\
		& {{\bf{q}}_k}\left[ N_2 \right] = {{\bf{q}}_{F,k}},\ \forall k, \\
        & \eqref{problemTimeC7}-\eqref{problemTimeC9},\\
		&  \left\| {{{\bf{q}}_k}\left[ {n + 1} \right] - {{\bf{q}}_k}\left[ n \right]} \right\| \le {{\tilde V}_{\max }},\ \forall k,n = 0, \cdots ,N_2 - 1,\\
        & \eqref{problemTimeC11}-\eqref{problemTimeC12}.
	\end{aligned}
\end{equation} 
 
 Note that the two problems share a similar form, and we focus on problem \eqref{problemTimePhase1} in the following. In particular, problem \eqref{problemTimePhase1} remains non-convex due to the non-convex constraint  \eqref{problemTimeC11}, and thus is difficult to be directly solved. To tackle this issue, a two-layer algorithm is proposed, where the outer layer aims to search over the number of time slots, and the inner layer solves the corresponding feasibility problem.   
 
 Specifically, in the inner layer, for given $N_1$, problem \eqref{problemTimePhase1} reduces to a feasibility problem, given by 
 \begin{equation}\label{timeFeasibilityProblem}
 \begin{aligned}
 {\rm{Find}}&\ \left\{ {{{\bf{q}}_k}\left[ n \right],\forall k,n} \right\}\\
 \mathrm{s.t.}&\ {{\bf{q}}_k}\left[ 0 \right] = {{\bf{q}}_{I,k}},\ \forall k, \\
 &\ {{\bf{q}}_k}\left[ {N_1} \right] = {\bf{q}}_{D,{\pi ^*}\left( k \right)},\ \forall k, \\
 &  {\left\| {{{\bf{q}}_k}\left[ n \right]} \right\|^2} \ge r_{\min }^2,\ \left\| {{{\bf{q}}_k}\left[ n \right]} \right\| \le {r_{\max }},\ \forall k,n,\\
 &  - \Theta  \le {\theta _k}\left[ n \right] \le \Theta,\ \forall k,n,\\
 &  - \Phi  \le {\phi _k}\left[ n \right] \le \Phi,\ \forall k,n,\\
 &\ \left\| {{{\bf{q}}_k}\left[ {n + 1} \right] - {{\bf{q}}_k}\left[ n \right]} \right\| \le {{\tilde V}_{\max }},\ \forall k,n = 0, \cdots ,{N_1} - 1, \\
 &\ {\left\| {{{\bf{q}}_k}\left[ n \right] - {{\bf{q}}_{k'}}\left[ n \right]} \right\|^2} \ge d_{\min }^2,\ \forall k, k'< k,n,\\
 &\ \eqref{problemTimeC12},
 \end{aligned}
 \end{equation}
 which is a non-convex optimization problem while can be efficiently solved with the SCA technique. Specifically, ${\left\| {{{\bf{q}}_k}\left[ n \right]} \right\|^2}$ is a convex function of ${{{\bf{q}}_k}\left[ n \right]}$, its first-order Taylor approximation provides a global lower bound, i.e., ${\left\| {{{\bf{q}}_k}\left[ n \right]} \right\|^2} \ge \left\| {{{\bf{q}}_k}\left[ n \right]} \right\|_{{\rm{lb}}}^2 \triangleq 2{\bf{\tilde q}}_k^T\left[ n \right]{{\bf{q}}_k}\left[ n \right] - {\left\| {{{{\bf{\tilde q}}}_k}\left[ n \right]} \right\|^2}$. Similarly, for given ${{{\bf{\tilde q}}}_k}\left[ n \right] - {{{\bf{\tilde q}}}_{k'}}\left[ n \right]$, we have ${\left\| {{{\bf{q}}_k}\left[ n \right] - {{\bf{q}}_{k'}}\left[ n \right]} \right\|^2} \ge \left\| {{{\bf{q}}_k}\left[ n \right] - {{\bf{q}}_{k'}}\left[ n \right]} \right\|_{{\rm{lb}}}^2 \triangleq  - {\left\| {{{{\bf{\tilde q}}}_k}\left[ n \right] - {{{\bf{\tilde q}}}_{k'}}\left[ n \right]} \right\|^2} + 2{\left( {{{{\bf{\tilde q}}}_k}\left[ n \right] - {{{\bf{\tilde q}}}_{k'}}\left[ n \right]} \right)^T}\left( {{{\bf{q}}_k}\left[ n \right] - {{\bf{q}}_{k'}}\left[ n \right]} \right)$. Besides,  the elevation angle interval constraints can be transformed into $z_k^2\left[ n \right]{\cos ^2}\Theta  \le \left( {x_k^2\left[ n \right] + y_k^2\left[ n \right]} \right){\sin ^2}\Theta $, $\forall k,n$. For given ${{\tilde x}_k}\left[ n \right]$ and ${{\tilde y}_k}\left[ n \right]$, we have $x_k^2\left[ n \right] + y_k^2\left[ n \right] \ge {\left[ {x_k^2\left[ n \right] + y_k^2\left[ n \right]} \right]_{{\rm{lb}}}} \triangleq 2{{\tilde x}_k}\left[ n \right]{x_k}\left[ n \right] + 2{{\tilde y}_k}\left[ n \right]{y_k}\left[ n \right] - \tilde x_k^2\left[ n \right] - \tilde y_k^2\left[ n \right]$. As a result, for given $\left\{ {{{{\bf{\tilde q}}}_k}\left[ n \right]} \right\}$, problem \eqref{timeFeasibilityProblem} is approximated by the following problem 
 \begin{equation}\label{timeFeasibilityConvexProblem}
 \begin{aligned}
 {\rm{Find}}&\ \left\{ {{{\bf{q}}_k}\left[ n \right],\forall k,n} \right\}\\
 \mathrm{s.t.}&\ {{\bf{q}}_k}\left[ 0 \right] = {{\bf{q}}_{I,k}},\ \forall k, \\
 &\ {{\bf{q}}_k}\left[ {N_1} \right] = {\bf{q}}_{D,{\pi ^*}\left( k \right)},\ \forall k, \\
 &\ \left\| {{{\bf{q}}_k}\left[ n \right]} \right\|_{{\rm{lb}}}^2 \ge r_{\min }^2,\ \left\| {{{\bf{q}}_k}\left[ n \right]} \right\| \le {r_{\max }},\ \forall k,n,\\
 &\ z_k^2\left[ n \right]{\cos ^2}\Theta  \le {\left[ {x_k^2\left[ n \right] + y_k^2\left[ n \right]} \right]_{{\rm{lb}}}}{\sin ^2}\Theta,\ \forall k,n,\\
 &\ - {y_k}\left[ n \right]\cos \Phi  \le {x_k}\left[ n \right]\sin \Phi,\ \forall k,n,\\
 &\ {y_k}\left[ n \right]\cos \Phi  \le {x_k}\left[ n \right]\sin \Phi,\ \forall k,n,\\
 &\ {x_k}\left[ n \right] \ge 0,\ \forall k,n,\\
 &\ \left\| {{{\bf{q}}_k}\left[ {n + 1} \right] - {{\bf{q}}_k}\left[ n \right]} \right\| \le {{\tilde V}_{\max }},\ \forall k,n = 0, \cdots ,{N_1} - 1, \\
 &\ \left\| {{{\bf{q}}_k}\left[ n \right] - {{\bf{q}}_{k'}}\left[ n \right]} \right\|_{{\rm{lb}}}^2 \ge d_{\min }^2,\ \forall k, k' < k,n,\\
 &\ \eqref{problemTimeC12},
 \end{aligned}
 \end{equation}
 which is a convex feasibility problem and can be solved via the standard convex optimization tools, such as CVX.
 
 It is worth noting that the trajectory feasibility is monotonic w.r.t. $N_1$. Then, in the outer layer, a bisection search can be applied to efficiently search over $N_1$. Moreover, problem \eqref{problemTimePhase2} is similarly solved, and the details are omitted for brevity. The worst-case computational complexity of stage 2 is ${\cal O}( {\sum\nolimits_{a = 1}^2 {{I_a}{B_a}{{\left( {KN_a^{{\rm{up}}}} \right)}^3}} } )$, where $I_a$ denotes the maximum number of iterations for each feasibility check in phase $a$, $B_a$ denotes the number of feasibility checks required by the bisection search in phase $a$, and ${N_a^{{\rm{up}}}}$ denotes a feasible upper bound on the number of time slots in phase $a$, respectively.
 
 Algorithm~\ref{alg2} summarizes the main procedures for solving problem \eqref{problemTime}. The worst-case computational complexity of Algorithm~\ref{alg2} is ${\cal O}( {| {{{\tilde {\cal R}}_I}} |\log | {{{\tilde {\cal R}}_F}} |{K^2}\sqrt K } + {\sum\nolimits_{a = 1}^2 {{I_a}{B_a}{{\left( {KN_a^{{\rm{up}}}} \right)}^3}} } )$.

 \begin{algorithm}[t]
 \caption{Proposed Two-Stage Algorithm for Problem \eqref{problemTime}}
 \label{alg2}
 \begin{algorithmic}[1]
 \STATE \textbf{Input:} The initial, desired, and final UAV swarm locations $\left\{ {{{\bf{q}}_{I,k}}} \right\}_{k = 1}^K$, $\left\{ {{{\bf{q}}_{D,i}}} \right\}_{i = 1}^K$, and $\left\{ {{{\bf{q}}_{F,k}}} \right\}_{k = 1}^K$, respectively. 
 \STATE Obtain the threshold pair $\left({\xi_1^{\star},\xi_2^{\star} } \right)$ and desired formation location assignment $\pi ^{\star}$ based on Algorithm~\ref{alg1}.
 \STATE Solve \eqref{problemTimePhase1} and \eqref{problemTimePhase2}, with the solutions denoted as $N_1^{\star}$ and $N_2^{\star}$, respectively.
 \STATE \textbf{Output:} The achieved transition time $\left( {N_1^{\star} + N_2^{\star}} \right){\delta _t}$. 
 \end{algorithmic}
 \end{algorithm}

 Finally, we present the accommodation of the resulting transition trajectories within the duration of $N$ time slots. Specifically, the number of transition time slots obtained by Algorithm~\ref{alg2} is ${N_{{\rm{tri}}}} = N_1^{\star} + N_2^{\star}$. If ${N_{{\rm{tri}}}} \le N$, UAV swarm follows the optimized transition trajectories, and hovers at the desired formation locations for the remaining $\left(N - {N_{{\rm{tri}}}}\right)$ time slots. Otherwise, the assignment is retained, while the adjusted formation locations $\left\{ {{{{\bf{\tilde q}}}_{D,i}}} \right\}_{i = 1}^K$, UAV swarm trajectory, and the number of slots $N_1$ and $N_2$ are jointly optimized to minimize the maximum squared displacement from the original desired formation locations, i.e.,  $\mathop {\max }\limits_{1 \le i \le K} {\left\| {{{{\bf{\tilde q}}}_{D,i}} - {{\bf{q}}_{D,i}}} \right\|^2}$, subject to $N_1 + N_2 = N$ and other UAV swarm trajectory constraints. For any given allocation $\left( {{N_1},{N_2}} \right)$, the problem can be solved via the SCA technique, and the feasible solution with the minimum objective value among the allocations is selected. The details are omitted for brevity. 

\section{Trajectory Optimization For Maximizing Average Achievable Sum-Capacity}\label{sectionCapacityTrajectory}
 In this section, we consider the average achievable sum-capacity maximization problem \eqref{optimizationProblem}. Similar to Lemma~\ref{SICMRTlemma}, it can be verified that the MRT beamforming is the optimal transmit beamforming for each time slot, and thus problem \eqref{optimizationProblem} is reduced to the following problem 
 \begin{equation}\label{OptimizationProblemTrajCom}
	\begin{aligned}
        \mathop {\max }\limits_{\left\{ {{{\bf{q}}_k}\left[ n \right],\forall k,n} \right\}}&\ \sum\limits_{n = 1}^N {{{\log }_2}\left| {{\bf{I}} + {M_t}\sum\limits_{k = 1}^K {\frac{{{P_k}{\beta _0}}}{{{\sigma ^2}r_k^2\left[ n \right]}}{{\bf{a}}_{R,k}}\left[ n \right]{\bf{a}}_{R,k}^H\left[ n \right]} } \right|}\\
		\mathrm{s.t.}&\ \eqref{rangeIntervalCon}-\eqref{iniAndFinLocationCon}.
	\end{aligned}
\end{equation}

 Problem \eqref{OptimizationProblemTrajCom} is a non-convex optimization problem, and thus is challenging to be solved directly. To this end, we propose an alternating optimization algorithm. Specifically, the UAV swarm trajectory is decomposed into the range component $\left\{ {{r_k}\left[ n \right],\forall k,n} \right\}$ and direction component $\left\{ {{\theta _k}\left[ n \right],{\phi _k}\left[ n \right],\forall k,n} \right\}$, and the two variables are optimized alternately until convergence. 

\subsection{UAV Swarm Range Component Optimization}
 For any given $\left\{ {{\theta _k}\left[ n \right],{\phi _k}\left[ n \right],\forall k,n} \right\}$, by introducing the slack variables $\left\{ {{b_k}\left[ n \right],\forall k,n} \right\}$, the sub-problem for optimizing the UAV swarm range component is equivalently expressed as 
 \begin{subequations}\label{OptimizationProblemTrajComRange}
	\begin{align}
        &\hspace{-0.5cm} \mathop {\max }\limits_{\left\{ {{r_k}\left[ n \right],{b_k}\left[ n \right],\forall k,n} \right\}} \sum\limits_{n = 1}^N {{{\log }_2}\left| {{\bf{I}} + {M_t}\sum\limits_{k = 1}^K {{b_k}\left[ n \right]{{\bf{a}}_{R,k}}\left[ n \right]{\bf{a}}_{R,k}^H\left[ n \right]} } \right|}\\
		\mathrm{s.t.}\  
        & 0 \le {b_k}\left[ n \right] \le \frac{{{P_k}{\beta _0}}}{{{\sigma ^2}r_k^2\left[ n \right]}},\forall k,n,\label{OptimizationProblemTrajComRangeC1}\\
        & {r_k}\left[ 0 \right]{{\bf{d}}_k}\left[ 0 \right] = {{\bf{q}}_{I,k}},\ \forall k,\label{OptimizationProblemTrajComRangeC2}\\
        & {r_k}\left[ N \right]{{\bf{d}}_k}\left[ N \right] = {{\bf{q}}_{F,k}},\ \forall k, \label{OptimizationProblemTrajComRangeC3}\\
        & {r_{\min }} \le {r_k}\left[ n \right] \le {r_{\max }},\ \forall k, n,\label{OptimizationProblemTrajComRangeC4}\\
		& {\left\| {{r_k}\left[ n \right]{{\bf{d}}_k}\left[ n \right] - 
          {r_{k'}}\left[ n \right]{{\bf{d}}_{k'}}\left[ n \right]} \right\|^2} \ge d_{\min }^2,\ \forall k' < k, n, \label{OptimizationProblemTrajComRangeC5}\\
		& \left\| {{r_k}\left[ n \right]{{\bf{d}}_k}\left[ n \right] - 
          {r_{k'}}\left[ n \right]{{\bf{d}}_{k'}}\left[ n \right]} \right\| \le {d_{\max }},\ \forall k' < k, n,\label{OptimizationProblemTrajComRangeC6}\\
        & \left\| {{r_k}\left[ {n + 1} \right]{{\bf{d}}_k}\left[ {n + 1} \right] - {r_k}\left[ n \right]{{\bf{d}}_k}\left[ n \right]} \right\| \le {{\tilde V}_{\max }},\notag\\ 
        &\ \ \ \ \ \ \ \ \ \ \ \ \ \ \ \ \ \ \ \ \forall k\ {\rm{ and }} \ n = 0, \cdots ,N - 1, \label{OptimizationProblemTrajComRangeC7}
	\end{align}
\end{subequations} 
 where the collision avoidance constraint is expressed as its equivalent form in \eqref{OptimizationProblemTrajComRangeC5}. It is observed that problem \eqref{OptimizationProblemTrajComRange} is a non-convex optimization problem due to the non-convex constraints \eqref{OptimizationProblemTrajComRangeC1} and \eqref{OptimizationProblemTrajComRangeC5}. To address this issue, we employ the SCA technique. Specifically, the term $\frac{{{P_k}{\beta _0}}}{{{\sigma ^2}r_k^2\left[ n \right]}}$ on the right-hand-side (RHS) of \eqref{OptimizationProblemTrajComRangeC1} is a convex and differentiable function of ${{r_k}\left[ n \right]}$ for ${r_k}\left[ n \right] > 0$, which is lower-bounded by its first-order Taylor expansion. For any ${{{\tilde r}_k}\left[ n \right]}$, we have 
 \begin{equation}
 \begin{aligned}
 \frac{{{P_k}{\beta _0}}}{{{\sigma ^2}r_k^2\left[ n \right]}} &\ge \frac{{{P_k}{\beta _0}}}{{{\sigma ^2}\tilde r_k^2\left[ n \right]}} - 2\frac{{{P_k}{\beta _0}}}{{{\sigma ^2}\tilde r_k^3\left[ n \right]}}\left( {{r_k}\left[ n \right] - {{\tilde r}_k}\left[ n \right]} \right)\\
 &= \frac{{{P_k}{\beta _0}}}{{{\sigma ^2}\tilde r_k^2\left[ n \right]}}\left( {3 - 2\frac{{{r_k}\left[ n \right]}}{{{{\tilde r}_k}\left[ n \right]}}} \right).
 \end{aligned}
 \end{equation}
 
 Besides, the term ${\left\| {{r_k}\left[ n \right]{{\bf{d}}_k}\left[ n \right] - {r_{k'}}\left[ n \right]{{\bf{d}}_{k'}}\left[ n \right]} \right\|^2}$ on the left-hand-side (LHS) of \eqref{OptimizationProblemTrajComRangeC5} is jointly convex w.r.t. ${r_k}\left[ n \right]$ and ${r_{k'}}\left[ n \right]$. For given ${{\tilde r}_k}\left[ n \right]$ and ${{\tilde r}_{k'}}\left[ n \right]$, we have 
 \begin{equation}
 \begin{aligned}
 &{\left\| {{r_k}\left[ n \right]{{\bf{d}}_k}\left[ n \right] - {r_{k'}}\left[ n \right]{{\bf{d}}_{k'}}\left[ n \right]} \right\|^2} \ge g_{k,k'}^{{\rm{lb}}}\left[ n \right]\\
 &\triangleq {\left\| {{{\tilde r}_k}\left[ n \right]{{\bf{d}}_k}\left[ n \right] - {{\tilde r}_{k'}}\left[ n \right]{{\bf{d}}_{k'}}\left[ n \right]} \right\|^2}\\
 &+ 2\left( {{{\tilde r}_k}\left[ n \right] - {{\tilde r}_{k'}}\left[ n \right]{\bf{d}}_k^T\left[ n \right]{{\bf{d}}_{k'}}\left[ n \right]} \right)\left( {{r_k}\left[ n \right] - {{\tilde r}_k}\left[ n \right]} \right)\\
 &+ 2\left( {{{\tilde r}_{k'}}\left[ n \right] - {{\tilde r}_k}\left[ n \right]{\bf{d}}_k^T\left[ n \right]{{\bf{d}}_{k'}}\left[ n \right]} \right)\left( {{r_{k'}}\left[ n \right] - {{\tilde r}_{k'}}\left[ n \right]} \right).
 \end{aligned}
 \end{equation}
 
 As a result, for given ${{\tilde r}_k}\left[ n \right]$ and ${{\tilde r}_{k'}}\left[ n \right]$, a lower bound on the optimal value of problem \eqref{OptimizationProblemTrajComRange} can be obtained by solving the following problem 
  \begin{equation}\label{OptimizationProblemTrajComRangesub}
	\begin{aligned}
        &\hspace{-0.5cm} \mathop {\max }\limits_{\left\{ {{r_k}\left[ n \right],{b_k}\left[ n \right],\forall k,n} \right\}} \sum\limits_{n = 1}^N {{{\log }_2}\left| {{\bf{I}} + {M_t}\sum\limits_{k = 1}^K {{b_k}\left[ n \right]{{\bf{a}}_{R,k}}\left[ n \right]{\bf{a}}_{R,k}^H\left[ n \right]} } \right|}\\
		\mathrm{s.t.}\  
        & 0 \le {b_k}\left[ n \right] \le \frac{{{P_k}{\beta _0}}}{{{\sigma ^2}\tilde r_k^2\left[ n \right]}}\left( {3 - 2\frac{{{r_k}\left[ n \right]}}{{{{\tilde r}_k}\left[ n \right]}}} \right),\forall k,n,\\
        & {r_k}\left[ 0 \right]{{\bf{d}}_k}\left[ 0 \right] = {{\bf{q}}_{I,k}},\ \forall k,\\
        & {r_k}\left[ N \right]{{\bf{d}}_k}\left[ N \right] = {{\bf{q}}_{F,k}},\ \forall k, \\
        & {r_{\min }} \le {r_k}\left[ n \right] \le {r_{\max }},\ \forall k, n,\\
		& g_{k,k'}^{{\rm{lb}}}\left[ n \right] \ge d_{\min }^2,\ \forall k' < k,
         n, \\
		& \left\| {{r_k}\left[ n \right]{{\bf{d}}_k}\left[ n \right] - 
          {r_{k'}}\left[ n \right]{{\bf{d}}_{k'}}\left[ n \right]} \right\| \le {d_{\max }},\ \forall k' < k, n,\\
        & \left\| {{r_k}\left[ {n + 1} \right]{{\bf{d}}_k}\left[ {n + 1} \right] - {r_k}\left[ n \right]{{\bf{d}}_k}\left[ n \right]} \right\| \le {{\tilde V}_{\max }},\\ 
        &\ \ \ \ \ \ \ \ \ \ \ \ \ \ \ \ \ \ \ \ \forall k\ {\rm{ and }} \ n = 0, \cdots ,N - 1. 
	\end{aligned}
\end{equation} 
 Since \eqref{OptimizationProblemTrajComRangesub} is a convex optimization problem, which can be efficiently solved using the standard convex optimization solvers, such as CVX.
 \vspace{-0.5cm}
\subsection{UAV Swarm Direction Component Optimization}
 For given $\left\{ {{r_k}\left[ n \right],\forall k,n} \right\}$, the sub-problem for optimizing the direction component is given by 

 \begin{subequations}\label{OptimizationProblemTrajComDire}
	\begin{align}
        &\hspace{-0.5cm}  \mathop {\max }\limits_{\left\{ {{\theta _k}\left[ n \right],{\phi _k}\left[ n \right],\forall k,n} \right\}} \sum\limits_{n = 1}^N {{{\log }_2}\left| {{\bf{I}} + \sum\limits_{k = 1}^K {\frac{{{M_t}{P_k}{\beta _0}}}{{{\sigma ^2}r_k^2\left[ n \right]}}{{\bf{a}}_{R,k}}\left[ n \right]{\bf{a}}_{R,k}^H\left[ n \right]} } \right|}  \\
	    {\rm{s.t.}}&\ {r_k}\left[ 0 \right]{{\bf{d}}_k}\left[ 0 \right] = {{\bf{q}}_{I,k}},\ \forall k,\label{OptimizationProblemTrajComDireC1}\\
        & {r_k}\left[ N \right]{{\bf{d}}_k}\left[ N \right] = {{\bf{q}}_{F,k}},\ \forall k, \label{OptimizationProblemTrajComDireC2}\\
        &  - \Theta  \le {\theta _k}\left[ n \right] \le \Theta ,\ \forall k, n 
        \label{OptimizationProblemTrajComDireC3}\\
		&  - \Phi  \le {\phi _k}\left[ n \right] \le \Phi,\ \forall k, n, 
        \label{OptimizationProblemTrajComDireC4}\\
		& {\left\| {{r_k}\left[ n \right]{{\bf{d}}_k}\left[ n \right] - 
          {r_{k'}}\left[ n \right]{{\bf{d}}_{k'}}\left[ n \right]} \right\|} \ge d_{\min },\ \forall k' < k, n, \label{OptimizationProblemTrajComDireC5}\\
		& \left\| {{r_k}\left[ n \right]{{\bf{d}}_k}\left[ n \right] - 
          {r_{k'}}\left[ n \right]{{\bf{d}}_{k'}}\left[ n \right]} \right\| \le {d_{\max }},\ \forall k' < k, n,\label{OptimizationProblemTrajComDireC6}\\
        & \left\| {{r_k}\left[ {n + 1} \right]{{\bf{d}}_k}\left[ {n + 1} \right] - {r_k}\left[ n \right]{{\bf{d}}_k}\left[ n \right]} \right\| \le {{\tilde V}_{\max }},\notag\\ 
        &\ \ \ \ \ \ \ \ \ \ \ \ \ \ \ \ \ \ \ \ \forall k\ {\rm{ and }} \ n = 0, \cdots ,N - 1. \label{OptimizationProblemTrajComDireC7}
	\end{align}
\end{subequations}

 Note that the user direction impacts the array response vector in terms of phase shifts, and the highly non-linear relationship renders problem \eqref{OptimizationProblemTrajComDire} difficult to be solved. To this end, we propose an alternating optimization algorithm, where the direction components of the UAV swarm users are optimized in an alternating manner until convergence. 

 Specifically, for the direction optimization of UAV $k$, let ${{\bf{A}}_k}\left[ n \right] \triangleq \sum\nolimits_{k' = 1,k' \ne k}^K {\frac{{{M_t}{P_{k'}}{\beta _0}}}{{{\sigma ^2}r_{k'}^2\left[ n \right]}}{{\bf{a}}_{R,k'}}\left[ n \right]{\bf{a}}_{R,k'}^H\left[ n \right]} $. The sum-capacity at time slot $n$ can be expressed as 
 \begin{equation}
 \begin{aligned}
 {C_k}\left[ n \right] & = {\log _2}\left| {{\bf{I}} + {{\bf{A}}_k}\left[ n \right] + \frac{{{M_t}{P_k}{\beta _0}}}{{{\sigma ^2}r_k^2\left[ n \right]}}{{\bf{a}}_{R,k}}\left[ n \right]{\bf{a}}_{R,k}^H\left[ n \right]} \right|\\
 & = {\log _2}\left| {{\bf{I}} + {{\bf{A}}_k}\left[ n \right]} \right| + \\
 & {\log _2}\left( {1 + \frac{{{M_t}{P_k}{\beta _0}}}{{{\sigma ^2}r_k^2\left[ n \right]}}{\bf{a}}_{R,k}^H\left[ n \right]{{\bf{B}}_k}\left[ n \right]{{\bf{a}}_{R,k}}\left[ n \right]} \right),
 \end{aligned}
 \end{equation}
 where the term ${\log _2}\left| {{\bf{I}} + {{\bf{A}}_k}\left[ n \right]} \right|$ is independent of the direction, and ${{\bf{B}}_k}\left[ n \right] \triangleq{\left( {{\bf{I}} + {{\bf{A}}_k}\left[ n \right]} \right)^{ - 1}}$. Thus, the direction component optimization of UAV $k$ is equivalent to 
 \begin{subequations}\label{OptimizationProblemTrajComDireSingle}
	\begin{align}
 &\hspace{-0.5cm}\mathop {\max } \limits_{\left\{ {{\theta _k}\left[ n \right],{\phi _k}\left[ n \right],\forall n} \right\}} \sum\limits_{n = 1}^N {{{\log }_2}\left( {1 + \frac{{{M_t}{P_k}{\beta _0}}}{{{\sigma ^2}r_k^2\left[ n \right]}}{\bf{a}}_{R,k}^H\left[ n \right]{{\bf{B}}_k}\left[ n \right]{{\bf{a}}_{R,k}}\left[ n \right]} \right)} \\
 {\rm{s.t.}}&\ {r_k}\left[ 0 \right]{{\bf{d}}_k}\left[ 0 \right] = {{\bf{q}}_{I,k}},\ \forall k,\label{OptimizationProblemTrajComDireSingleC1}\\
        & {r_k}\left[ N \right]{{\bf{d}}_k}\left[ N \right] = {{\bf{q}}_{F,k}},\ \forall k, \label{OptimizationProblemTrajComDireSingleC2}\\
        &  - \Theta  \le {\theta _k}\left[ n \right] \le \Theta ,\ \forall k, n 
        \label{OptimizationProblemTrajComDireSingleC3}\\
		&  - \Phi  \le {\phi _k}\left[ n \right] \le \Phi,\ \forall k, n, 
        \label{OptimizationProblemTrajComDireSingleC4}\\
		& {\left\| {{r_k}\left[ n \right]{{\bf{d}}_k}\left[ n \right] - {r_{k'}}\left[ 
          n \right]{{\bf{d}}_{k'}}\left[ n \right]} \right\|^2} \ge d_{\min }^2,\ \forall k' \ne k, n, \label{OptimizationProblemTrajComDireSingleC5}\\
		& {\left\| {{r_k}\left[ n \right]{{\bf{d}}_k}\left[ n \right] - 
          {r_{k'}}\left[ n \right]{{\bf{d}}_{k'}}\left[ n \right]} \right\|^2} \le {d_{\max }^2},\ \forall k' \ne k, n,\label{OptimizationProblemTrajComDireSingleC6}\\
        & \left\| {{r_k}\left[ {n + 1} \right]{{\bf{d}}_k}\left[ {n + 1} \right] - {r_k}\left[ n \right]{{\bf{d}}_k}\left[ n \right]} \right\| \le {{\tilde V}_{\max }},\notag\\ 
        &\ \ \ \ \ \ \ \ \ \ \ \ \ \ \ \ \ \ \ \ \forall k\ {\rm{ and }} \ n = 0, \cdots ,N - 1, \label{OptimizationProblemTrajComDireSingleC7}
	\end{align}
\end{subequations} 
    where the collision avoidance and swarm cohesion constraints are equivalently expressed as \eqref{OptimizationProblemTrajComDireSingleC5} and \eqref{OptimizationProblemTrajComDireSingleC6}. 

 To facilitate efficient optimization, we discretize the continuous angle region into a finite direction codebook, i.e., ${\Omega _{{\rm{dic}}}} = \left\{ {\left. {\left( {{\theta ^{\left( l \right)}},{\phi ^{\left( l \right)}}} \right)} \right| - \Theta  \le {\theta ^{\left( l \right)}} \le \Theta , - \Phi  \le {\phi ^{\left( l \right)}} \le \Phi } \right\}$, and the direction vector corresponding to the $l$-th codeword is denoted as ${{\bf{d}}^{\left( l \right)}}$, where $l \in {\cal L}\triangleq \left\{{1,\cdots, L} \right\} $, with $L = \left| {{\Omega _{{\rm{dic}}}}} \right|$. 
 Note that the initial and final UAV directions are fixed by their corresponding locations and are not required to belong to $\Omega _{\rm{dic}}$. As a result, the direction codebook is used for the intermediate time slots $n= 1, \cdots, N-1$. For the $k$-th UAV at time slot $n= 1, \cdots, N-1$, we define the following direction index set satisfying the constraints \eqref{OptimizationProblemTrajComDireSingleC5} and \eqref{OptimizationProblemTrajComDireSingleC6}, given by 
 \begin{equation}
 \begin{aligned}
 {{\cal L}_k}\left[ n \right] & {\hspace{-1.5pt}=} \Big\{ {\left. {l \in {\cal L}} \right|Z_{k,k'}^{{\rm{low}}}\left[ n \right] \le {{( {{{\bf{d}}^{\left( l \right)}}} )^T}}{{\bf{d}}_{k'}}\left[ n \right] \le Z_{k,k'}^{{\rm{up}}}\left[ n \right],} \Big. \Big. {\forall k' \ne k} \Big\},
 \end{aligned}
 \end{equation}
 where $Z_{k,k'}^{{\rm{low}}}\left[ n \right] = \frac{{r_k^2\left[ n \right] + r_{k'}^2\left[ n \right] - d_{\max }^2}}{{2{r_k}\left[ n \right]{r_{k'}}\left[ n \right]}}$ and $Z_{k,k'}^{{\rm{up}}}\left[ n \right] = \frac{{r_k^2\left[ n \right] + r_{k'}^2\left[ n \right] - d_{\min }^2}}{{2{r_k}\left[ n \right]{r_{k'}}\left[ n \right]}}$, respectively. Besides, the feasible direction indices at time slot $1$ that can be reached from the fixed initial direction are given by
 \begin{equation}
 {{\cal L}_{I,k}}\left[ 1 \right] = \left\{ {\left. {l \in {{\cal L}_k}\left[ 1 \right]} \right|{{({{\bf{d}}^{\left( l \right)}})}^T}{{\bf{d}}_k}\left[ 0 \right] \ge \frac{{r_k^2\left[ 1 \right] + r_k^2\left[ 0 \right] - \tilde V_{\max }^2}}{{2{r_k}\left[ 1 \right]{r_k}\left[ 0 \right]}}} \right\}.
 \end{equation}

 It is worth mentioning that the maximum speed constraint couples the direction selections at the adjacent time slots, and thus the direction codewords cannot be selected independently for different time slots. Suppose that UAV $k$ selects the $l$-th codeword at time slot $n$, the $m$-th codeword at time slot $n-1$ is a feasible predecessor of the $l$-th codeword if $\left\| {{r_k}\left[ n \right]{{\bf{d}}^{\left( l \right)}} - {r_k}\left[ {n - 1} \right]{{\bf{d}}^{\left( m \right)}}} \right\| \le {\tilde V_{\max }}$. For $n = 2,\cdots,N-1$, the feasible predecessor index set associated with the $l$-th codeword at time slot $n$ is defined as 
 \begin{equation}
 \begin{aligned}
 &{{\cal S}_{k,l}}\left[ n \right] = \Big\{ {\left. m \in {{\cal L}_k}\left[ {n - 1} \right] \right|}{( {{{\bf{d}}^{\left( l \right)}}})^T}{{\bf{d}}^{\left( m \right)}} \Big.\\
 &\ \ \ \ \ \ \ \ \ \ \Big.  \ge \frac{{r_k^2\left[ n \right] + r_k^2\left[ {n - 1} \right] - \tilde V_{\max }^2}}{{2{r_k}\left[ n \right]{r_k}\left[ {n - 1} \right]}} \Big\},
 \end{aligned}
 \end{equation}
 which contains all feasible indices at time slot $n-1$ from which UAV $k$ can reach the $l$-th codeword at time slot $n$. With the direction codebook and associated feasible sets, the direction component optimization for each UAV user can be solved via DP.
  
 Let ${w_{k,l}}\left[ n \right] = {\log _2}(1 + \frac{{{M_t}{P_k}{\beta _0}}}{{{\sigma ^2}r_k^2\left[ n \right]}}{({\bf{a}}_{R,k}^{\left( l \right)}\left[ n \right])^H}{{\bf{B}}_k}\left[ n \right]{\bf{a}}_{R,k}^{\left( l \right)}\left[ n \right])$ denote the incremental sum-capacity obtained when UAV $k$ selects the $l$-th codeword at time slot $n$, and ${f_{k,l}}\left[ n \right]$ denote the maximum accumulated value when UAV $k$ selects the $l$-th codeword at time slot $n$. Since the direction of the initial location is fixed, ${f_{k,l}}\left[ 1 \right]$ is initialized as
 \begin{equation}\label{initializefkl1}
 {f_{k,l}}\left[ 1 \right] = \left\{ \begin{split}
 &{w_{k,l}}\left[ 1 \right],\ \ {\rm if}\ l \in {{\cal L}_{I,k}}\left[ 1 \right],\\
 &- \infty,\ \ \ \ \ {\rm otherwise}.
 \end{split} \right.
 \end{equation}
 
 Then, for $l \in {{\cal L}_k}\left[ n \right]$, $n = 2, \cdots ,N-1$, we have the following Bellman recursion
 \begin{equation}\label{bellmanRecursion}
 {f_{k,l}}\left[ n \right] = {w_{k,l}}\left[ n \right] + \mathop {\max }\limits_{m \in {{\cal S}_{k,l}}\left[ n \right]} {f_{k,m}}\left[ {n - 1} \right].
 \end{equation}
 In particular, if ${{\cal S}_{k,l}}\left[ n \right] = \emptyset $, i.e., the $l$-th codeword cannot be reached at time slot $n$, and thus we set ${f_{k,l}}\left[ n \right] =  - \infty $. To recover the optimized direction component, the predecessor index achieving the maximum value is recorded as 
 \begin{equation}\label{preIndex}
 {\eta _{k,l}}\left[ n \right] = \arg \mathop {\max }\limits_{m \in {{\cal S}_{k,l}}\left[ n \right]} {f_{k,m}}\left[ {n - 1} \right]. 
 \end{equation}
 
 Moreover, the set of direction indices at time slot $N-1$ from which the direction of the final location can be reached is defined as 
 \begin{equation}
 \begin{aligned}
 {{\cal L}_{F,k}}\left[ {N - 1} \right] = \left\{ {\left. {l \in {{\cal L}_k}\left[ {N - 1} \right]} \right|{{({{\bf{d}}^{\left( l \right)}})}^T}{{\bf{d}}_k}\left[ N \right]} \right.\\
 \ge \left. {\frac{{r_k^2\left[ {N - 1} \right] + r_k^2\left[ N \right] - \tilde V_{\max }^2}}{{2{r_k}\left[ {N - 1} \right]{r_k}\left[ N \right]}}} \right\}.
 \end{aligned}
 \end{equation}
 The optimal direction index at time slot $N-1$ is obtained as 
 \begin{equation}\label{directionIndexNMinus1}
 l_k^{\star}\left[ {N - 1} \right] = \arg \mathop {\max }\limits_{l \in {{\cal L}_{F,k}}\left[ {N - 1} \right]} {f_{k,l}}\left[ {N - 1} \right].
 \end{equation}
 Subsequently, in the backtracking process, the optimal codeword trajectory is given by 
 \begin{equation}\label{codewordTrajectoryBacktracking}
 l_k^{\star}\left[ {n - 1} \right] = {\eta _{k,l_k^{\star}\left[ n \right]}}\left[ n \right],\ n = N-1, \cdots, 2.
 \end{equation}

 The main procedure for solving problem \eqref{OptimizationProblemTrajComDire} is summarized in  Algorithm~\ref{alg3}. Moreover, since the objective function value is non-decreasing over each iteration, Algorithm~\ref{alg3} can be guaranteed to converge.

 {
\floatstyle{tightalgo}
\restylefloat{algorithm}
 \begin{algorithm}[t]
 \caption{Proposed DP-Based Algorithm for Solving \eqref{OptimizationProblemTrajComDire}}
 \label{alg3}
 \begin{algorithmic}[1]
 \STATE \textbf{Input:} The UAV user range component $\left\{ {{r_k}\left[ n \right],\forall k,n} \right\}$, and the direction codebook ${\Omega _{{\rm{dic}}}}$.
 \REPEAT
 \STATE \textbf{for} $k = 1:K$ \textbf{do}
 \STATE \quad Construct the feasible direction index sets $\left\{ {{{\cal L}_k}\left[ n \right],} \right.$\\
 \quad $\left. { n = 1, \cdots ,N - 1} \right\}$, ${{\cal L}_{I,k}}\left[ 1 \right]$, ${{\cal L}_{F,k}}\left[ {N - 1} \right]$, and the\\
 \quad predecessor index sets $\left\{ {{{\cal S}_{k,l}}\left[ n \right]}, n =2,\cdots,N-1 \right\}$.
 \STATE \quad Calculate ${w_{k,l}}\left[ n \right]$, $\forall l \in {{{\cal L}_k}\left[ n \right]},n=1,\cdots,N-1$.
 \STATE \quad Initialize ${f_{k,l}}\left[ 1 \right]$ based on \eqref{initializefkl1}.
 \STATE \quad \textbf{for} $n = 2:N-1$ \textbf{do}
 \STATE \quad \quad \textbf{for} $l \in {{\cal L}_k}\left[ n \right]$ \textbf{do}
 \STATE \quad \quad \quad Calculate ${f_{k,l}}\left[ n \right]$ based on \eqref{bellmanRecursion}, and record \\
 \quad \quad \quad ${\eta _{k,l}}\left[ n \right]$ based on \eqref{preIndex}.
 \STATE \quad \quad \textbf{end for}
 \STATE \quad \textbf{end for} 
 \STATE \quad Obtain the optimal direction index at time slot $N-1$ \\
 \quad based on \eqref{directionIndexNMinus1}, and recover the optimal intermediate\\
 \quad codewords based on \eqref{codewordTrajectoryBacktracking}.
 \STATE \quad Obtain the optimized direction component as $(\theta _k^ \star \left[ n \right],$\\ 
 \quad $\phi _k^ \star \left[ n \right]) = ({\theta ^{\left( {l_k^ \star \left[ n \right]} \right)}},{\phi ^{\left( {l_k^ \star \left[ n \right]} \right)}})$,\ $n=1,\cdots,N-1$, with \\
 \quad the directions of the initial and final locations fixed.
 \STATE \textbf{end for}
 \UNTIL the fractional increase in the objective function value is below a given threshold.
 \STATE \textbf{Output:} The optimized direction component $\left\{ {\theta _k^{\star}\left[ n \right],} \right.$
 $\left. {\phi _k^{\star}\left[ n \right],\forall k,n} \right\}$.
 \end{algorithmic}
 \end{algorithm} 
}
 
 \vspace{-0.3cm}
\section{Numerical Results}\label{sectionNumericalResult}
 In this section, numerical results are presented to evaluate the performance of the proposed UAV swarm formation design. Each UAV user is equipped with $M_t = 4$ antennas. The minimum and maximum ranges for each user are $r_{\min} = 100$ m and $r_{\max} = 500$ m, respectively. The minimum collision avoidance distance is $d_{\min} = 10$ m, and the maximum allowable separation between any two users is $d_{\max} = 500$ m. The maximum elevation and azimuth angles are $\Theta = \Phi = {60^ \circ }$. The maximum speed of UAV users is $V_{\max} = 10$ m/s. The final location of each UAV user is set to be identical to its initial location. The reference range is set as ${r_0} = 100$ m. 
 Unless otherwise stated, the signal-to-noise ratio (SNR) at the reference range is $30$ dB. The BS is equipped with $M_r = 64$ antennas, with $M_{r,y} = M_{r,z} = 8$.

 \begin{figure}[!t]
 \setlength{\abovecaptionskip}{-0.05cm}
 \setlength{\belowcaptionskip}{-0.1cm}
 \centering
 \centerline{\includegraphics[width=3.0in,height=2.25in]{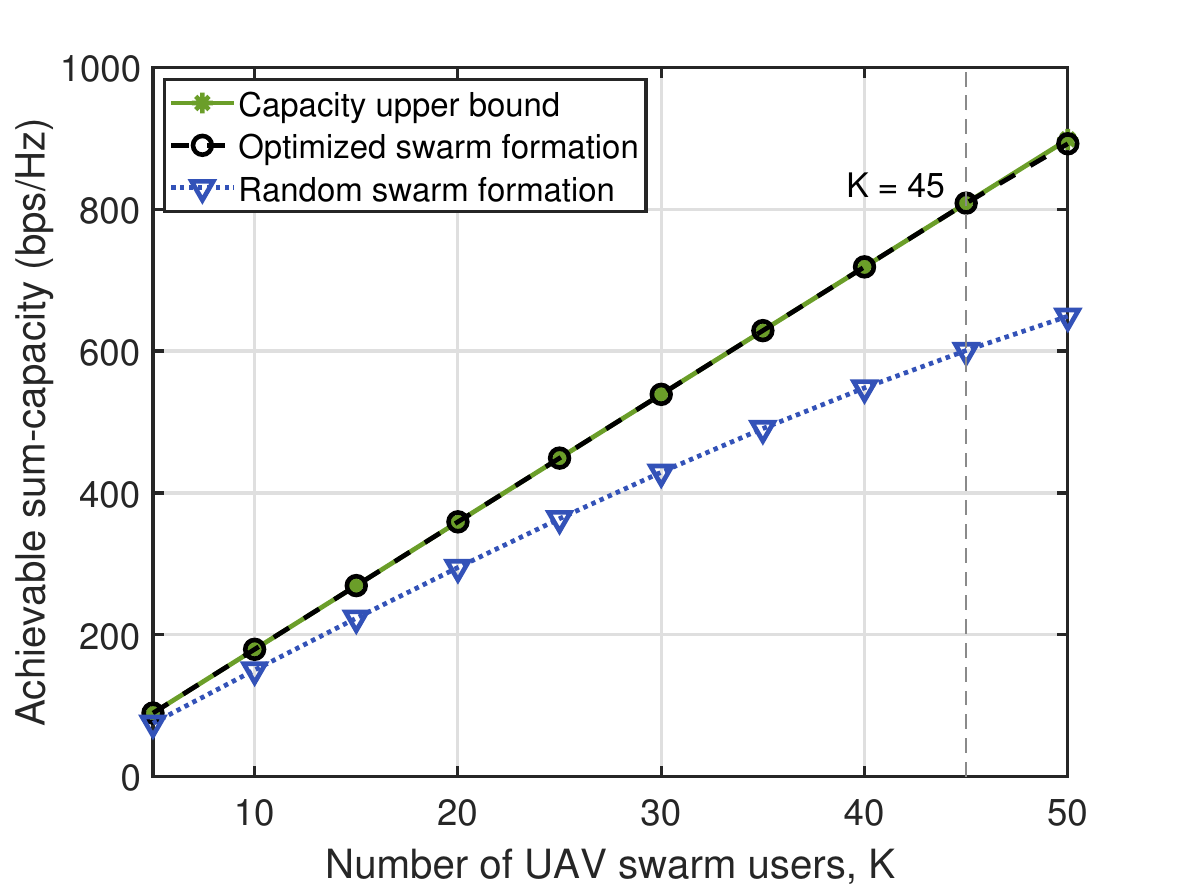}}
 \caption{Achievable sum-capacity versus the number of UAV swarm users.}
 \label{fig:averageSumRateVersusUserNumberFormation}
 \vspace{-0.7cm}
 \end{figure}
 
 For the UAV swarm formation optimization, Fig.~\ref{fig:averageSumRateVersusUserNumberFormation} shows the achievable sum-capacity versus the number of UAV swarm users. 
 Under the considered setup, the number of orthogonal user directions is $D_{\rm{ortho}} = 45$. As a comparison, a random swarm formation is considered, where the locations of users are randomly generated within the feasible region. It is observed that when $K \le 45$, the proposed UAV swarm formation scheme reaches the upper bound given in \eqref{maximumSumCapacity}, as expected, and the performance gap between the upper bound and proposed scheme is negligible when $K = 50$. Besides, the proposed UAV swarm formation scheme significantly outperforms the benchmark scheme of random swarm formation, which is expected since the proposed scheme can flexibly adjust the locations to balance the beamforming gain improvement and IUI mitigation.
 
 \begin{figure}[!t]
 \setlength{\abovecaptionskip}{-0.05cm}
 \setlength{\belowcaptionskip}{-0.1cm}
 \centering
 \centerline{\includegraphics[width=3.0in,height=2.25in]{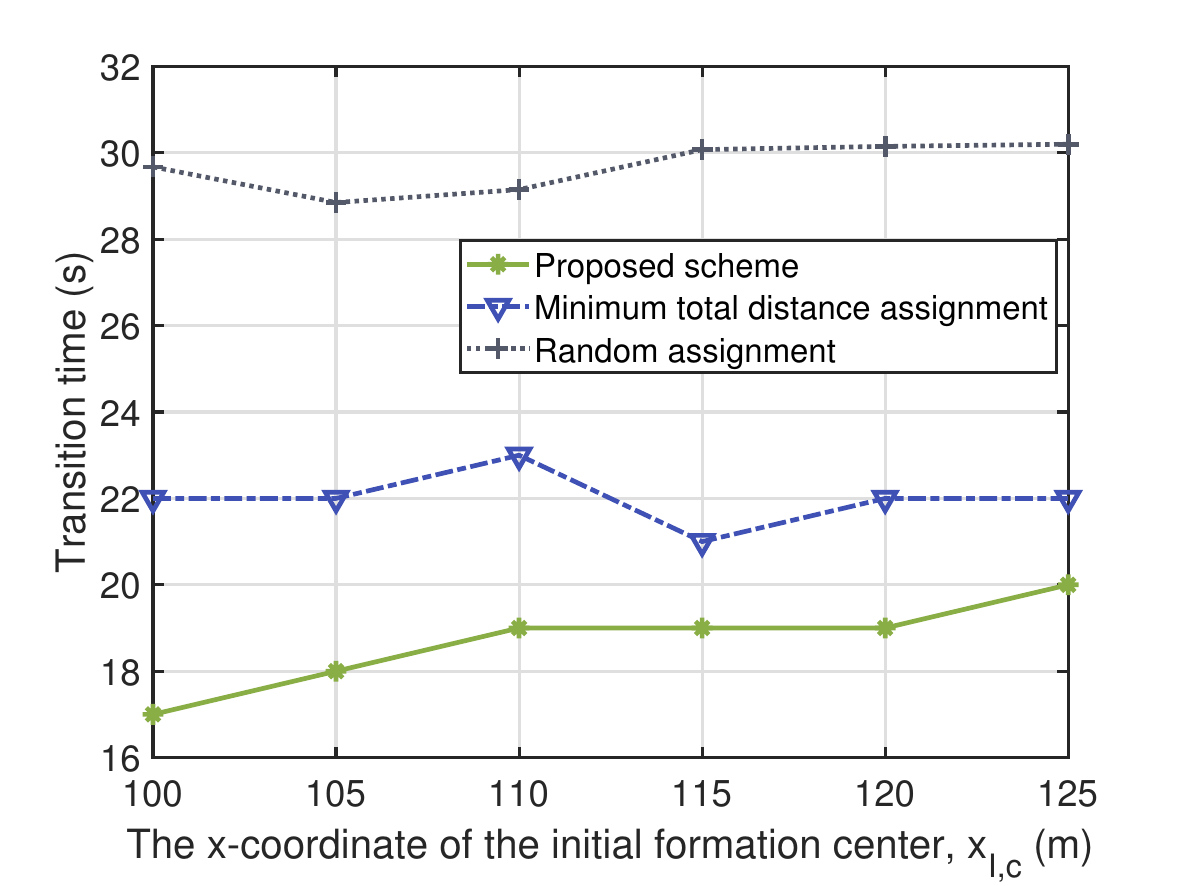}}
 \caption{The transition time versus the $x$-coordinate of the initial formation center $x_{I,c}$.}
 \label{fig:transitionTimeVersusDistance}
 \vspace{-0.7cm}
 \end{figure}
 Fig.~\ref{fig:transitionTimeVersusDistance} shows the transition time versus the $x$-coordinate of the initial formation center $x_{I,c}$. The $K = 45$ UAV users are initially arranged as a uniform planar formation parallel to the $y$-$z$ plane, and the center of the initial formation is denoted as ${{\bf{q}}_{I,c}} = {\left[ {{x_{I,c}},0,0} \right]^T}$. Then, the initial locations of the $K = 45$ UAV users can be obtained by setting the inter-UAV spacing to $d_{\min} = 10$ m. The final location of each UAV user is set to be identical to its initial location. As a comparison, we consider the following two benchmark schemes: 1) Minimum total distance assignment: the scheme aims to minimize the total travel distance over the two phases, i.e., $\mathop {\min }\limits_{\pi  \in \Pi } \sum\nolimits_{k = 1}^K ({{r_{k,\pi \left( k \right)}^I + r_{k,\pi \left( k \right)}^F}})$, and the problem is solved based on the Hungarian algorithm. After obtaining the assignment strategy, the same UAV swarm trajectory optimization as in Section~\ref{subSectionStage2TrajectoryOptimization} is applied; 
 2) Random assignment: the desired formation locations are randomly assigned to UAV users, followed by the same UAV swarm trajectory optimization. It is observed that the transition time of the proposed scheme is significantly shorter than those of the two benchmark schemes. This is because the transition time is determined by the bottleneck UAV, i.e., the UAV requiring the largest number of time slots, and the proposed scheme can better balance the travel distances among UAV users. By contrast, despite minimizing the total travel distance, the minimum total distance assignment scheme does not take into account the maximum travel distance in each phase. Thus, an assignment with a small total travel distance may still result in a relatively long transition time if one UAV user is assigned a substantially longer travel distance. It is also observed that the performance gap between the proposed scheme and the minimum total distance assignment scheme generally decreases as $x_{I,c}$ increases, which is mainly due to the fact that the displacement component along the $x$-axis dominates the travel distance, and the impact of different formation location assignments becomes less pronounced. Moreover, the random assignment scheme results in the longest transition time among the schemes, since it neglects the relationship among the initial, desired formation, and final locations.

 \begin{figure}[!t]
 \setlength{\abovecaptionskip}{-0.05cm}
 \setlength{\belowcaptionskip}{-0.1cm}
 \centering
 \centerline{\includegraphics[width=3.0in,height=2.25in]{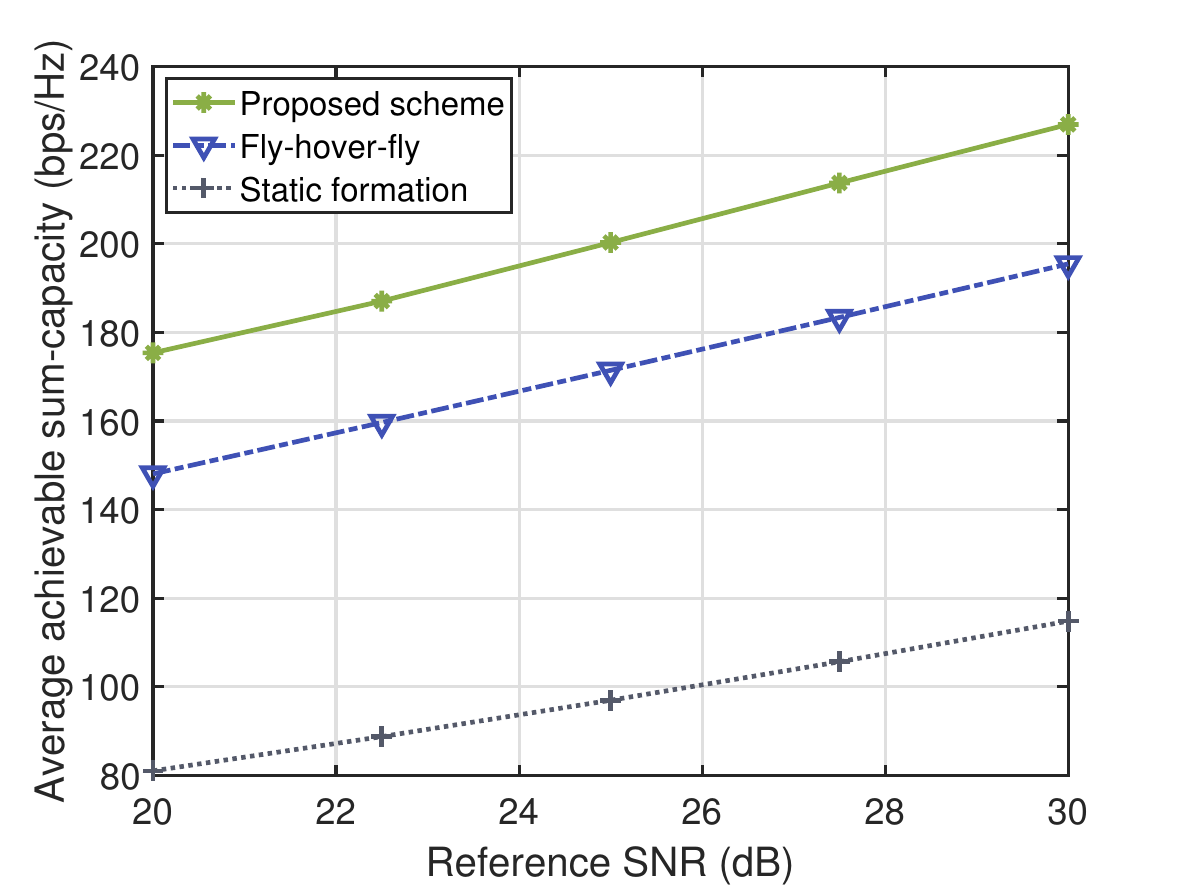}}
 \caption{Average achievable sum-capacity versus the reference SNR.}
 \label{fig:averageSumCapacityVersusSNR}
 \vspace{-0.5cm}
 \end{figure}
 
 Fig.~\ref{fig:averageSumCapacityVersusSNR} shows the average achievable sum-capacity versus the reference SNR. The number of antennas at the BS is $M_r = 16$, with $M_{r,y} = M_{r,z} = 4$. The $K = 16$ UAV users are initially arranged in a uniform planar formation parallel to the $y$-$z$ plane, with $x_{I,c} = 100$ m and inter-UAV spacing being $d_{\min} = 10$ m. The number of time slots is $N = 60$. For comparison, we consider the following two benchmark schemes: 1) Fly-hover-fly: the UAV swarm follows the minimum transition time trajectory from the initial locations to the desired formation locations, and then to the final locations, with the intermediate remaining time slots hovering at the desired formation locations; 2) Static formation: the UAV swarm remains static at the initial locations over all the time slots. It is observed that the average achievable sum-capacities of all the schemes increase with the reference SNR, as expected. Moreover, the proposed scheme is superior to the benchmark scheme of fly-hover-fly. This is expected since the scheme of fly-hover-fly neglects the communication performance during the UAV swarm movement, whereas the proposed scheme aims to maximize the sum-capacity over all the time slots. It is also observed that the proposed scheme significantly outperforms the benchmark scheme of static formation, which demonstrates the benefit of trajectory optimization in exploiting coordinated user mobility to maintain favorable channel conditions for MIMO UAV swarm communications. 
 
 \begin{figure}[!t]
 \setlength{\abovecaptionskip}{-0.05cm}
 \setlength{\belowcaptionskip}{-0.1cm}
 \centering
 \centerline{\includegraphics[width=3.0in,height=2.25in]{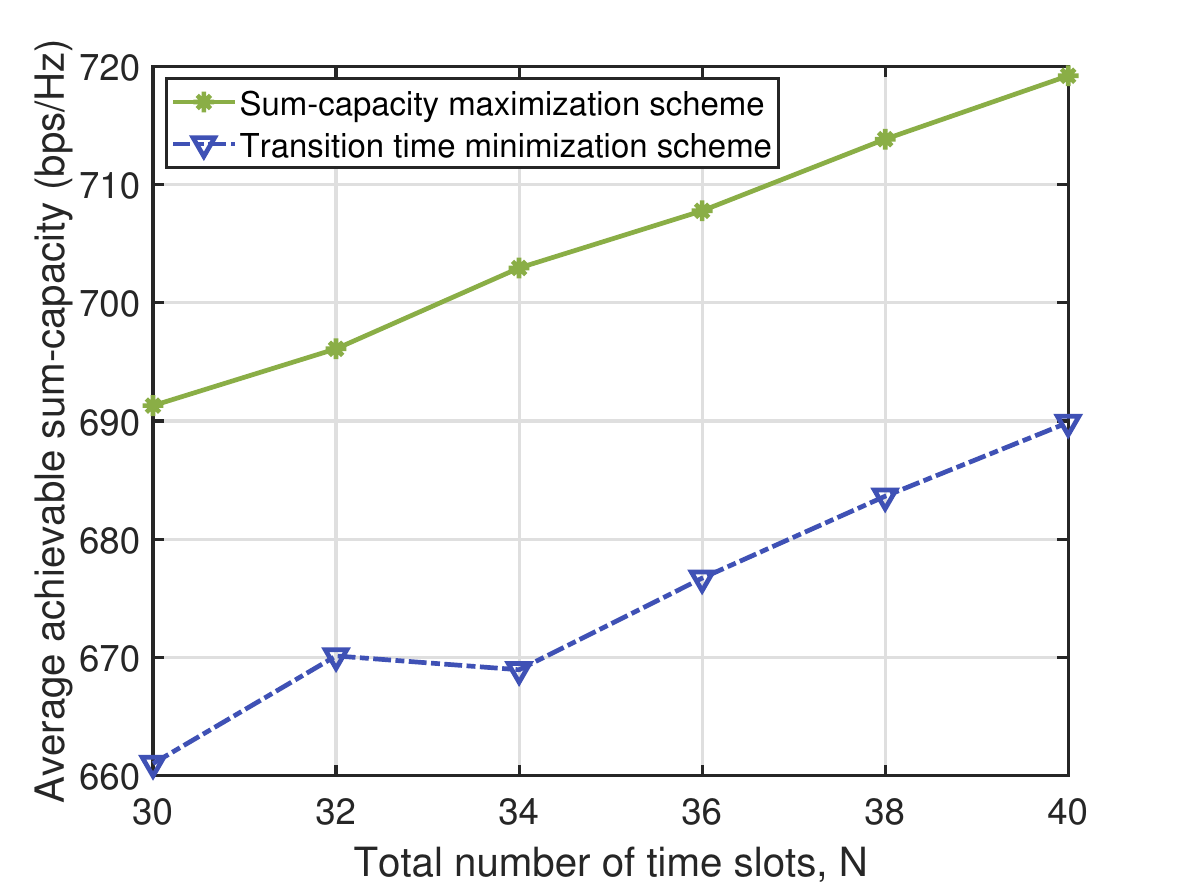}}
 \caption{Average achievable sum-capacity versus the total number of time slots.}
 \label{fig:averageSumCapacityVersusSlot}
 \vspace{-0.7cm}
 \end{figure}
  
 Last, Fig.~\ref{fig:averageSumCapacityVersusSlot} shows the average achievable sum-capacity versus the total number of time slots $N$ for the sum-capacity maximization and transition time minimization schemes.
 The number of UAV users is $K = 45$. The number of transition time slots obtained by Algorithm~\ref{alg2} is $N_{\rm tri} = 34$. When $N < N_{\rm tri}$, the transition time minimization scheme adjusts the intermediate formation locations and UAV swarm trajectory based on the procedures at the end of Section~\ref{sectionTimeTrajectory}. It is observed that the sum-capacity maximization scheme consistently yields a better performance than the transition time minimization scheme. This is expected since the former exploits the coordinated user mobility to improve the sum-capacity over all the $N$ time slots, while the latter aims to reduce the transition time without accounting for the impact of trajectory adjustment on the sum-capacity. It is also observed that the transition time minimization scheme incurs a slight performance loss as $N$ increases from $32$ to $34$. This is because the adjusted formation at $N = 32$ achieves a sum-capacity close to that of the original formation obtained in Section~\ref{sectionCapacityFormation}. Thus, although the average sum-capacity achieved by the transition-time minimization scheme increases, its growth is insufficient to compensate for the increase in the number of time slots, leading to a slight decrease in the average achievable sum-capacity.  
 
 \vspace{-0.2cm}
\section{Conclusion}\label{sectionConclusion}
 This paper considered an uplink MU-MIMO communication system with UAV swarm users. By exploiting the coordinated user mobility, the average achievable sum-capacity was maximized by jointly optimizing the transmit covariance matrix and formation of UAV swarm users. We first studied a relaxed static formation optimization problem and characterized the maximum sum-capacity when mutually orthogonal user channels were available. An optimized UAV swarm formation was then obtained under practical constraints. Next, a two-stage algorithm was proposed to minimize the UAV swarm transition time to and from the optimized formation. Furthermore, we proposed an alternating optimization algorithm to maximize the average achievable sum-capacity through the optimization of range and direction components. Numerical results showed that the proposed schemes significantly outperformed various benchmark schemes, thanks to the design DoFs brought by UAV swarm formation optimization.

\begin{appendices}
 \vspace{-0.2cm}
\section{Proof of Lemma~\ref{orthogonalConditionlemma}}\label{proofOfOrthogonalConditionlemma}
 With ${{\bf{H}}_k} = \frac{{{r_0}}}{{{r_k}}}{{\bf{a}}_{R,k}}{\bf{a}}_{T,k}^H$ and \eqref{receiveOrthogonal}, it follows that ${\bf{H}}_k^H{{\bf{H}}_{k'}} = {\bf{0}}$, and thus the sufficient condition is proved. On the other hand, we show the necessary condition by contradiction. Suppose, on the contrary, there exists ${\bf{a}}_{R,k}^H{{\bf{a}}_{R,k'}} \ne 0$ such that ${\bf{H}}_k^H{{\bf{H}}_{k'}} = {\bf{0}}$. Specifically, ${\bf{H}}_k^H{{\bf{H}}_{k'}} = \frac{{r_0^2}}{{{r_k}{r_{k'}}}}{\bf{a}}_{R,k}^H{{\bf{a}}_{R,k'}}{{\bf{a}}_{T,k}}{\bf{a}}_{T,k'}^H$,
 since $\frac{{r_0^2}}{{{r_k}{r_{k'}}}} \ne 0$ and ${\bf{a}}_{R,k}^H{{\bf{a}}_{R,k'}} \ne 0$, we should have ${{\bf{a}}_{T,k}}{\bf{a}}_{T,k'}^H = {\bf{0}}$. Moreover, ${{\bf{a}}_{T,k}}$ and ${{\bf{a}}_{T,k'}}$ are non-zero vectors, and if we choose the indices $j$ and $j'$ such that ${a_{T,k,j}} \ne 0$ and ${a_{T,k',j'}} \ne 0$, the $\left( {j,j'} \right)$-th element of ${{\bf{a}}_{T,k}}{\bf{a}}_{T,k'}^H$ is ${a_{T,k,j}}{a_{T,k',j'}^{*}} \ne 0$. This contradicts ${{\bf{a}}_{T,k}}{\bf{a}}_{T,k'}^H = {\bf{0}}$. The proof of Lemma~\ref{orthogonalConditionlemma} is thus completed.
  
 \vspace{-0.3cm}
 \section{Proof of Lemma~\ref{SICMRTlemma}}\label{proofOfSICMRTlemma}
 With the Cauchy-Schwarz inequality and power constraint ${\left\| {{{\bf{w}}_k}} \right\|^2} \le {P_k}$, we have 
 \begin{equation}
 {\left| {{\bf{a}}_{T,k}^H{{\bf{w}}_k}} \right|^2}  \mathop  \le \limits^{\left( a \right)} {\left\| {{{\bf{a}}_{T,k}}} \right\|^2}{\left\| {{{\bf{w}}_k}} \right\|^2}
 \mathop  \le \limits^{\left( b \right)} {P_k}{\left\| {{{\bf{a}}_{T,k}}} \right\|^2} = {P_k}{M_t},
 \end{equation}
 where the equality in $\left( a \right)$  holds if and only if ${{\bf{w}}_k} = {\zeta_k} {{\bf{a}}_{T,k}}$ for some ${\zeta_k}$, i.e., MRT beamforming, and the equality in $\left( b \right)$ holds when $\zeta _k = \sqrt {{P_k}/{M_t}}$, with the corresponding MRT transmit beamforming given by ${{\bf{w}}_k} = \sqrt {{P_k}/{M_t}} {{\bf{a}}_T}\left( {{{\bf{q}}_k},{{\bf{u}}_k}} \right)$.
 
 Let ${{\bf{M}}_{{\rm{MRT}}}} \triangleq {\bf{I}} + {M_t}\sum\nolimits_{k = 1}^K {\frac{{{P_k}{\beta _0}}}{{{\sigma ^2}r_k^2}}{{\bf{a}}_{R,k}}{\bf{a}}_{R,k}^H} $ denote the matrix corresponding to the MRT beamforming, and ${\bf{M}}( {\left\{ {{{\bf{w}}_k}} \right\}_{k = 1}^K} ) \triangleq {\bf{I}} + \sum\nolimits_{k = 1}^K {\frac{{{\beta _0}}}{{{\sigma ^2}r_k^2}}{{| {{\bf{a}}_{T,k}^H{{\bf{w}}_k}} |^2}}{{\bf{a}}_{R,k}}{\bf{a}}_{R,k}^H}$ denote the matrix corresponding to any $\left\{ {{{\bf{w}}_k}} \right\}_{k = 1}^K$ satisfying ${\left\| {{{\bf{w}}_k}} \right\|^2} \le {P_k}$. Then, we have $ {{\bf{M}}_{{\rm{MRT}}}} - {\bf{M}}( {\left\{ {{{\bf{w}}_k}} \right\}_{k = 1}^K} ) =\sum\nolimits_{k = 1}^K {\frac{{{\beta _0}}}{{{\sigma ^2}r_k^2}}( {{P_k}{M_t} - {{| {{\bf{a}}_{T,k}^H{{\bf{w}}_k}}|^2}}} ){{\bf{a}}_{R,k}}{\bf{a}}_{R,k}^H}$, which implies $ {{\bf{M}}_{{\rm{MRT}}}} - {\bf{M}}( {\left\{ {{{\bf{w}}_k}} \right\}_{k = 1}^K} )$ is a positive semidefinite matrix.
 Accordingly, $\log \left| {{{\bf{M}}_{{\rm{MRT}}}}} \right| \ge \log \left| {{\bf{M}}(\left\{ {{{\bf{w}}_k}} \right\}_{k = 1}^K)} \right|$, i.e., the MRT beamforming gives the maximum value. This completes the proof of Lemma~\ref{SICMRTlemma}.

\end{appendices}

 
\bibliographystyle{IEEEtran}
\bibliography{refUAVSwarmUE}

\end{document}